\documentclass[11pt,letterpaper]{article}
\usepackage[T1]{fontenc}
\usepackage{babel}
\usepackage{verbatim}
\usepackage{bm}
\usepackage{amsmath,amstext,amsthm,amssymb}
\usepackage{thmtools}
\usepackage{thm-restate}
\usepackage{standalone}
\usepackage{float}
\usepackage{xspace}
\usepackage{graphicx}
\usepackage{mathtools}
\usepackage{subcaption,array}
\usepackage{wrapfig}
\usepackage{booktabs}
\usepackage{makecell}
\usepackage{array}
\usepackage{multirow}
\usepackage[usenames,dvipsnames]{xcolor}
\usepackage{tikz}
\usetikzlibrary{arrows.meta,decorations.pathmorphing}
\usepackage{wrapfig}
\usepackage{boxedminipage,wrapfig}
\usepackage{pifont}%

\usepackage[letterpaper,top=1in,bottom=2cm,left=1in,right=1in,marginparwidth=1.75cm,footskip=1cm]{geometry}
\usepackage[font={small,it}]{caption}
\usepackage{amssymb}
\usepackage{amsthm}
\usepackage{comment}
\usepackage{mdframed}
\usepackage{xspace}
\usepackage{multicol}
\usepackage{tabularx}
\usepackage{makecell}
\usepackage{parskip}

\usepackage[ruled,vlined,linesnumbered,algonl,procnumbered]{algorithm2e}
\SetEndCharOfAlgoLine{}
\SetKwComment{Comment}{\footnotesize$\triangleright$\ }{}
\SetCommentSty{mycommfont}

\usepackage{enumitem}
\usepackage{nicefrac}

\makeatletter
\@ifundefined{newcounteralias}{}{%
  \renewcommand\thmt@autorefsetup{%
    \@xa\def\csname\thmt@envname autorefname\@xa\endcsname\@xa{\thmt@thmname}%
  }%
}
\makeatother

\newtheorem{theorem}{Theorem}[section]
\newtheorem{lemma}[theorem]{Lemma}

\newtheorem{observation}[theorem]{Observation}

\newtheorem{claim}[theorem]{Claim}
\newtheorem*{claim*}{Claim}
\newtheorem{definition}[theorem]{Definition}

\newtheorem{remark}[theorem]{Remark}

\allowdisplaybreaks

\declaretheoremstyle[
    bodyfont=\normalfont  %
]{upright}

\usepackage{graphicx}
\usepackage[colorlinks=true, allcolors=blue]{hyperref}
\usepackage[nameinlink]{cleveref}
\crefname{restatethm}{theorem}{theorems}
\Crefname{restatethm}{Theorem}{Theorems}
\Crefname{restatecor}{Corollary}{Corollaries}

\newcommand{\calF}{\mathcal{F}}
\newcommand{\calG}{\mathcal{G}}

\newcommand{\calI}{\mathcal{I}}

\newcommand{\calM}{\mathcal{M}}

\newcommand{\bc}{\textbf{c}}
\newcommand{\bx}{\textbf{x}}
\newcommand{\bd}{\textbf{d}}

\newcommand{\bh}{\textbf{h}}
\newcommand{\Bf}{\textbf{f}}
\newcommand{\bq}{\textbf{q}}

\DeclareMathOperator{\poly}{poly}

\newcommand{\EE}{\mathbb{E}}

\newcommand{\PP}{\mathbb{P}}

\newcommand{\RR}{\mathbb{R}}

\newcommand{\ZZ}{\mathbb{Z}}

\newcommand{\OPT}{\mathtt{OPT}}

\usepackage[colorinlistoftodos,textsize=tiny,textwidth=2cm,color=green!50!gray]{todonotes}

\newlength\hwhatcwidth%
\newlength\hwhatuwidth%
\newcommand*\halfwidehat[1]{%
  \settowidth\hwhatcwidth{\ensuremath{#1}}%
  \settowidth\hwhatuwidth{\ensuremath{\mathrm{#1}}}%
  \addtolength\hwhatuwidth{-\hwhatcwidth}%
  \makebox[0pt][l]{%
    \kern\dimexpr0.25\hwhatcwidth-0.667\hwhatuwidth\relax%
    \ensuremath{\widehat{\vphantom{#1}\rule{0.5\hwhatcwidth}{0pt}}}%
  }#1%
}%

\usepackage{todonotes}

\newcommand{\eat}[1]{}
\renewcommand{\emptyset}{\varnothing}

\crefname{observation}{observation}{observations}
\Crefname{observation}{Observation}{Observations}
\Crefname{proposition}{Proposition}{Propositions}
\Crefname{open}{Open Question}{Open Questions}

\Crefname{algocf}{Algorithm}{Algorithms}
\crefname{algocfline}{line}{lines}
\Crefname{invariant}{Invariant}{Invariants}
\Crefname{claim}{Claim}{Claims}
\Crefname{subclaim}{Subclaim}{Subclaims}
\Crefname{thm}{Theorem}{Theorems}
\Crefname{lem}{Lemma}{Lemmas}
\Crefname{restatelem}{Lemma}{Lemmas}

\newcommand{\conv}{\mathrm{conv}}

\newcommand{\by}{\mathbf{y}}

\newcommand{\bp}{\mathbf{p}}

\newcommand{\bb}{\mathbf{b}}
\newcommand{\bone}{\mathbf{1}}
\usepackage{enumitem}

\usepackage{authblk}

\title{Exact (Min-Cost) Arborescence Packing and Tree Packing \\ in Almost-Linear Time}

\author[1]{Henry Fleischmann}
\author[2]{Thatchaphol Saranurak}
\author[2]{Benyu Wang}
\author[2]{Zhaienhe Zhou}
\affil[1]{Carnegie Mellon University $\{\texttt{hfleisch}\}$\texttt{@cs.cmu.edu}}
\affil[2]{University of Michigan $\{\texttt{thsa}, \texttt{benyuw},\texttt{zehzhou}\}$\texttt{@umich.edu}}

\date{\today}
\begin{document}

\maketitle

\begin{abstract}
We give a randomized algorithm for min-cost exact arborescence packing in $m^{1+o(1)}$ time when the cost is bounded by a polynomially large $W$. This improves upon previous works~\cite{gabow1995matroid,bhalgat2008fast,zhou2026minimum} even when costs are not involved. 

In undirected graphs, we also give an $m^{1+o(1)}$ time algorithm for min-cost $k$-tree packing when the graph contains $k$ edge-disjoint spanning trees. Importantly, this running time is independent of $k$. The results also extend to the min-cost version of $k$-intersection~\cite{gabow1995matroid} and forest packing for general graphs, by a simple reduction.

Our algorithm extends the novel iterative arborescence sampling procedure discovered in \cite{fleischmann2026directed}. We show that, by performing the mixing flow subroutine using min-cost flows, after $O(\log n)$ rounds of sampling, one can not only recover the directed minimum cut, but also recover the union of all arborescences in the min-cost arborescence packing by simply inspecting the underlying flow.

We then use a similar iterative tree sampling procedure to split the underlying undirected graph into spanning trees, and finally use a new simple combinatorial approach for tree exchange to recover the arborescence packing when given a spanning tree packing.
\end{abstract}

\paragraph{AI Methodology.} This work was motivated by the recent result solving directed mincut in almost-linear time via the new framework of iteratively refining the distribution of guide trees \cite{fleischmann2026directed}. We explore more applications of this framework. We first aimed for an $\tilde{O}(km)$ time algorithm for $k$-arborescence packing using guide trees, but ended up with a simple, somewhat ad hoc tree $\tilde{O}(kn)$ time algorithm for converting the trees in a tree-decomposition of a $k$-intersection into a $k$-arborescence packing. Combined with~\cite{gabow1995matroid}, this gives the desired $\tilde{O}(km)$ running-time for $k$-arborescence packing. This initial result was obtained using GPT-6 Astra on September 17, 2026. Subsequently, we aimed for an $m^{1+o(1)}$ time algorithm. The first result on min-cost $k$-intersection was obtained using GPT-6 Astra on October 29, given a prompt suggesting applying the approach of \cite{fleischmann2026directed}. 

At that point it was clear that we should aim to solve the problem of computing $k$-spanning-trees packing in undirected graphs; this was the only remaining detail for obtaining an efficient algorithm for min-cost arborescence packing. We obtained this result using GPT-6 Astra on November 7, after several rounds of interactions. This result follows the same original framework of \cite{fleischmann2026directed}: it refines the distribution of guide trees and mixing flows, but using a more complex network. Then, from November 13, we spent time digesting and re-writing the result. The manuscript is human-written. An independent work \cite{hexagon:2612.01707v1} very recently also obtained some of the results in this paper using GPT-6.3 Astra.



\newpage


\section{Introduction}


Let $G=(V,E)$ be a directed uncapacitated graph with $n$ vertices and $m$ arcs, and let $r\in V$ be a root vertex. We say $G$ is \emph{$k$-rooted connected} if every non-empty vertex set $S \subseteq V$ with $r \notin S$ has at least $k$ incoming arcs. An \emph{arborescence} rooted at $r$ is a directed spanning tree in which every vertex is reachable from $r$. The \emph{arborescence packing problem} asks for $k$ such trees with pairwise disjoint arc sets. A classical result from Edmonds~\cite{edmonds1973edge} states that $G$ contains $k$ arc-disjoint arborescences if and only if it is \emph{$k$-rooted connected}.

A recent work \cite{fleischmann2026directed} shows that given a graph $G$, one can determine if $G$ is $k$-rooted connected in $m^{1+o(1)}$ time independent of $k$. Given their result and approach, our goal is to also find an algorithm for explicit arborescence packing in $m^{1+o(1)}$ time.

\paragraph{Previous Results.}
For $k$-rooted connected graphs, Gabow~\cite{gabow1995matroid} shows how to construct a union of the arborescences as a \emph{complete $k$-intersection} in $O(km\log n)$ time, with a separate step that computes an arborescence packing in $O(k^2n^2)$. A more recent work~\cite{bhalgat2008fast} gives an algorithm based on the splitting-off technique using time $\tilde{O}(km+k^4n)$.\footnote{Throughout the paper, $\tilde{O}(\cdot)$ hides $\poly\log(n)$ factors.} When costs are involved, Gabow and Xu~\cite{gabowEfficientAlgorithmsIndependent1989,gabow1995matroid,gabowEfficientTheoreticPractical1996} show algorithms running in $\tilde{O}(m\sqrt{n}\log W)$ for integral costs (and $O(kmn)$ for real costs).
A recent work \cite{zhou2026minimum} gives $\tilde{O}(km+k^4n)$ for the min-cost arborescence packing problem with \emph{real} costs.


These bounds are efficient for fixed small $k$, but they still have a heavy dependency on the connectivity; in general, $k$ may be as large as $\Omega(n)$. Therefore, a natural question is:
\begin{center}
	\emph{Can we solve arborescence packing in $m^{1+o(1)}$ time, independent of the connectivity $k$?}
\end{center}
\paragraph{Our result.}
We answer this question in the affirmative, giving an $m^{1+o(1)}$ time randomized algorithm that finds a $k$-arborescence packing with high probability. Our algorithm also solves the \emph{min-cost} version, when the costs are polynomially bounded:

\begin{theorem}\label{thm:main-result}
	Let $G$ be a directed, unit-capacity graph  that is $k$-rooted connected and with integral edge costs bounded by a polynomially large $W$. There is a randomized algorithm that, with high probability, computes a min-cost $k$-arborescence packing inside of $G$ in $m^{1+o(1)}$ time.
\end{theorem}

\paragraph{Previous Work on Cuts.} The literature for rooted minimum cut extends far beyond \cite{fleischmann2026directed}. Early results include Even--Tarjan~\cite{even1975network}, Mansour--Schieber~\cite{mansour1989finding}, and Hao--Orlin~\cite{hao1994faster}. Gabow's matroid approach~\cite{gabow1995matroid} gives $\widetilde O(mk)$ time for unweighted graphs. Chekuri--Quanrud~\cite{chekuri2021rooted} obtain near-quadratic time for unweighted simple digraphs, and Cen et al.~\cite{cen2022minimum} obtain an algorithm that runs in $m^{1+o(1)}\min\{\sqrt n,n/m^{1/3}\}$ time for general capacitated graphs. Several recent works also obtain almost-linear time approximations~\cite{jiang2026approximating,quanrud2026approximating,mosenzon2026almost}.

\paragraph{Tree Packing and Forest Packing.} As a consequence of a subroutine of our main result, we also give an efficient algorithm for computing a min-cost \emph{tree packing} in graphs containing $k$ edge-disjoint spanning trees.

\begin{restatable}{restatethm}{treepack}\label{thm:k-trees}
	Given an undirected, unit-capacity graph $H$ with integral edge costs bounded by a polynomial weight $W$ and containing an edge-disjoint union of $k$ trees, there is a randomized algorithm that computes a min-cost $k$-tree packing in $m^{1+o(1)}$ time.
\end{restatable}

We prove \Cref{thm:k-trees} in \Cref{sec:split}. A min-cost packing of $k$ \emph{forests} can also be obtained via a simple reduction, which we discuss in \Cref{sec:k-forest}. In the setting without edge-costs, computing a maximum packing $k$ forests subsumes two other well-known problems. As a consequence, our work gives the first $m^{1 + o(1)}$ time algorithms for (1) computing a packing of $k$ spanning trees if one exists (corresponding to $\OPT = (n-1)k$), and (2) constructive arboricity, the problem of finding the minimum partition of a graph into forests ($\OPT = m$ implies the arboricity is at most $k$). 

\paragraph{Related Work in Forest Packing.} The problem is studied through matroid union algorithms in~\cite{gabow1992forests}. More recent results in~\cite{blikstad2023fast,quanrud2024faster} give $\widetilde O(m+(kn)^{3/2})$ bounds for undirected forest packing. Another recent work~\cite{arkhipov2026faster} gives an
$O(k^3\min\{kn,m\}\log^2 n+k m^{1+o(1)})$ algorithm by extending the $k$-intersection framework in~\cite{gabow1995matroid}. This gives the first almost-linear time algorithm when $k$ is subpolynomial.  When costs are involved, \cite{zhou2026minimum} gives $\tilde{O}(km^{1+o(1)}+k^5n)$ for the min-cost forest packing problem with real costs.
Recently, Gholami et al.~\cite{gholami2026constructive} gave a constructive algorithm for arboricity in $O(\min\{n^{2+o(1)},m^{4/3+o(1)}\})$ time. All prior works took $\Omega(n^3)$ time when $k = \Omega(n)$. 

\paragraph{Concurrent Work.} Independent of our work, a very recent manuscript by Terao~\cite{hexagon:2612.01707v1} has also obtained min-cost packing of $k$ forests in $m^{1+o(1)}$ time, using techniques similar to those in \Cref{sec:split}.


Two other recent manuscripts~\cite{hexagon:2612.02038v1, gholami2026constructivearboricityalmostlineartime}
have also obtained related results using different approaches. Arkhipov and Kolmogorov~\cite{hexagon:2612.02038v1} gave an almost-linear-time reduction from min-cost $k$-forest packing to $k$-forest decomposition (similar to the tree splitting problem in \Cref{sec:split}), while Gholami et al.~
\cite{gholami2026constructivearboricityalmostlineartime} obtained a deterministic almost-linear-time algorithm for $k$-forest decomposition in multigraphs. Combining their results also gives min-cost packing of $k$ forests in $m^{1+o(1)}$ expected time.

\subsection{Overview}

We now discuss three steps in our approach towards $k$-arborescence packing. \Cref{thm:main-result} is direct from the combination of the steps. We first show that the framework in \cite{fleischmann2026directed} can be used to efficiently compute a min-cost \emph{complete $k$-intersection}, the union of all arborescences in the min-cost arborescence packing:

\begin{restatable}[Complete $k$-intersection]{restatethm}{kinter} \label{thm:k-inter}
	Given a directed, unit-capacity graph $G$ that is $k$-rooted connected, with integral costs bounded by a polynomially large $W$, there is a randomized algorithm that computes a min-cost complete $k$-intersection $H \subseteq G$ in $m^{1+o(1)}$ time.
\end{restatable}

We prove the theorem in \Cref{sec:k-inter}. The algorithm uses the same framework as in \cite{fleischmann2026directed}. It starts with an arbitrary arborescence $T$ (called the \emph{guide tree}). In each iteration, it runs the \emph{mixing flow} subroutine in one max-flow call, which gives a random arc set $F$ rounded from a fractional flow $\bh$. 

Let us highlight the conceptual difference in how \cite{fleischmann2026directed} and our paper employ the same algorithmic framework for very different purposes. 
In \cite{fleischmann2026directed}, the goal is to control the distribution of arborescence $T$ so that the marginal probability of every edge is at most $1/k$. This implies that $T$ $1$-respects a mincut with constant probability, which is known to be sufficient for computing a directed  mincut \cite{cen2022minimum}. In contrast, our goal is for the support of $T$ to lie entirely within the support of the min-cost $k$-intersection. We show that by running a \emph{min-cost} mixing flow instead of any feasible mixing flow, this goal can be achieved with high probability after $O(\log n)$ rounds as well.  We note that even if the goal is to find a complete $k$-intersection without edge costs, our technique still requires calling min-cost mixing flow.


Now suppose we have already obtained a complete $k$-intersection $H$; such a graph $H$ decomposes into $k$ arborescences. To make progress towards computing such a decomposition, we first find an underlying \emph{tree decomposition} as in \cite{gabow1995matroid}. That is, we view $H$ as an undirected graph, and decompose it into \emph{spanning trees}:

\begin{restatable}[Tree Split]{restatecor}{treesplit}\label{cor:tree-split}
	Given an undirected graph $H$ as union of $k$ spanning trees, there is a randomized algorithm that partitions $H$ into $k$ spanning trees $\{T_i\}$ in $m^{1+o(1)}$ time with high probability.
\end{restatable}

\Cref{cor:tree-split} follows immediately from \Cref{thm:k-trees}. Therefore, we will mostly focus on the proof of \Cref{thm:k-trees} in \Cref{sec:split}. The strategy here is to recursively solve the following problem: Let $k_1 = \lfloor k/2 \rfloor$ and $k_2 = \lceil k/2 \rceil$, and split the edges in $H$ into two graphs $H_1$ and $H_2$, where $H_1$ is a union of $k_1$ trees and $H_2$ is a union of $k_2$ trees. Such a split can also be characterized by a matroid intersection problem, which we define in \Cref{sec:split}.

Here, we again consider a similar approach to \cite{fleischmann2026directed}, with our twist of using min-cost mixing flows. However, this time we instead maintain \emph{two} guide trees $T_1,T_2$ for the two graphs $H_1,H_2$. We still iteratively update them via mixing flow subroutines. We show that, within $O(\log^2 n)$ rounds, the mixing flows we compute will converge and indicate a valid partition $(H_1^*,H_2^*)$. The partition can then be read straight from the final mixing flows.

However, this only gives  a decomposition into $k$ \emph{spanning trees}.  Our last subroutine converts this into a decomposition into \emph{arborescences} by repeatedly exchanging the edges in the tree packing. 

\begin{restatable}[Tree Exchange]{restatethm}{treeexchange}\label{thm:tree-exchange}
	Given a complete $k$-intersection $H$, together with its
	partition into $k$ spanning trees $\{T_i\}$, one can repartition all its arcs into $k$ spanning out-arborescences $\{A_i\}$ rooted at $r$ in
	$O(kn\log^2 n)$ time. The algorithm is deterministic.
\end{restatable}

We use a simple and novel approach for this part. A nice consequence of this tree exchange theorem is a \emph{deterministic} arborescence packing algorithm within time $O(km\log n+kn\log^2 n)$. This follows from the fact that Gabow~\cite{gabow1995matroid} already gave a deterministic algorithm for computing a complete $k$-intersection with an underlying spanning tree partition in $O(km\log n+kn\log^2 n)$ time.

\section{Preliminaries}

Below, we are given a directed, uncapacitated graph $G$ with a distinguished root $r$. Ignore all incoming edges of $r$. Parallel edges are allowed (and loops are ignored). We assume the graph $G$ is $k$-rooted connected, so a complete $k$-intersection always exists. Throughout the work we distinguish spanning \emph{trees} and \emph{arborescences}: A \emph{tree} can have its arcs in any direction, while an \emph{arborescence} is a tree with arcs directed  from root $r$ to leaves.

For a vertex set $S \subseteq V$, let $G[S]$ be the subgraph induced by $S$ and $E[S]$ be the edge set in $G[S]$. We use $\delta_G^-(S) = \{(u,v) \in E: u \notin S, v \in S\}$ and $\delta_G^+(S) = \{(u,v) \in E : u \in S, v \notin S\}$ to denote the sets of arcs entering and leaving $S$, respectively. We omit the subscript $G$ when clear. For a vertex $v$, we abbreviate $\delta^-(v) = \delta^-(\{v\})$ and similarly $\delta^+(v)$. We use $d_G^-(v) = |\delta_G^-(v)|$ and $d_G^+(v) = |\delta_G^+(v)|$ to denote its in- and out-degrees.

A graph is \emph{$k$-rooted connected} if any non-empty vertex set $S \not\ni r$ has $|\delta_G^-(S)| \geq k$, by \cite{edmonds1973edge}, one can pack $k$ disjoint arborescences rooted at $r$ for \emph{$k$-rooted connected} graphs.

We use the following definition about min-cost flows: In a directed graph $G$ with edge capacities and costs, we say a \emph{demand} $\bd$ is routable if there exists a flow from sources $\{v: \bd(v)<0\}$ to terminals $\{v: \bd(v)>0\}$ routing exactly the demand $\bd$. We note that min-cost flow can be computed in $m^{1+o(1)}$ time with high probability:

\begin{theorem}[Min-Cost Flow, \cite{chen2022maximum}]
Given a flow network with demand $\bd$ and polynomially large integral cost $\bc$ on edges, one can compute an exact integral minimum-cost flow routing $\bd$ (or report that $\bd$ is not routable) in $m^{1+o(1)}$ time with high probability.
\end{theorem}

Similar to \cite{fleischmann2026directed}, we also use the following theorem about flow rounding as a subroutine in the mixing flow framework. It rounds fractional flows into integral flows with the same expectation:

\begin{theorem}[Flow rounding, \cite{kang2015flow}] \label{thm:flow-rounding}
    Let $H = (V,E)$ be a flow network and $\bd :V \to \ZZ$ a vertex demand. Let $\textbf{f} : E \to \RR$ be a flow satisfying $\bd$. Then, there exists an $O(|E| \log |V|)$-time randomized algorithm outputting an integral flow $\widehat{\textbf{f}}$ also satisfying $\bd$ such that, for each $e \in E$,
    \begin{enumerate}
        \item $\EE[\widehat{\textbf{f}}_e] = \textbf{f}_e$, and 
        \item $\lfloor \textbf{f}_e \rfloor \leq \widehat{\textbf{f}}_e \leq \lceil \textbf{f}_e \rceil$.
    \end{enumerate}
\end{theorem}

\subsection{Isolation Lemma}

Below we usually assume that there exists a \emph{unique} min-cost object that we want (for example, a \emph{unique} min-cost $k$-intersection). We use the following isolation lemma in \cite{mulmuley1987matching}:

\begin{lemma}
    \label{lem:isolation}
     Suppose independent uniformly random costs in $1, \dots, W$ are given for all elements in a set of size $m$, then for any fixed nonempty family $\calF$, there is a unique min-cost member inside $\calF$ with probability at least $1-m/W$.
\end{lemma}

Below we usually set $W$ as a large polynomial in $m$, therefore, with high probability, a random cost assignment will give a \emph{unique} set with minimum cost $\OPT$ inside any family.

\subsection{Matroids}

\paragraph{Matroids.} We use $\calM = (U,\calI)$ to denote a matroid $\calM$ with ground set $U$ and independent set family $\calI$. For a set $S \subseteq U$, its rank function is defined by $r(S)$. For matroids $\calM_1 = (U_1,\calI_1)$ and $\calM_2 = (U_2,\calI_2)$ on disjoint ground sets, their direct sum $\calM_1 \oplus \calM_2 = (U_1 \cup U_2,\calI = \{I_1 \cup I_2: I_1 \in \calI_1, I_2 \in \calI_2\})$ is also a matroid. For a matroid $\calM = (U,\calI)$, its $k$-fold union $\calM^k$ has ground set $U$ and $I\subseteq U$ is independent in $\calM^k$ if $I$ can be partitioned into $k$ independent sets in $\calM$.

For a graph $G=(V,E)$, its graphic matroid is $\calM = (E,\calI)$ where an edge set $F \in \calI$ if and only if $F$ is a forest. A $k$-fold graphic matroid is a $k$-fold union of a graphic matroid. An edge set $F$ is independent in the $k$-fold graphic matroid $\calM^k(G)$ if and only if $F$ partitions into $k$ forests. By Nash-Williams Theorem, this holds if and only if $|F[S]| \leq k(|S|-1)$ for every nonempty vertex set $S$. A uniform matroid is a matroid in which the independent sets are the sets containing at most $t$ elements for a fixed $t$, and a partition matroid is a direct sum of uniform matroids.

\paragraph{Matroid Intersection and Polytope.} Let $\calM_1, \calM_2$ be matroids on the same ground set $U$, with rank functions $r_1$ and $r_2$. We consider their intersection $\calM_1 \cap \calM_2 = (U, \calI_1 \cap \calI_2)$ that contains all common independent sets. We will use the matroid intersection polytope theorem of Edmonds.
\begin{theorem} [\cite{edmonds1979matroid}] \label{thm:matroid-intersection-polytope}
Let $\calM_1, \calM_2$ be matroids on the same ground set $U$, with rank functions $r_1$ and $r_2$. Then,
\[
\conv(\mathbf{1}_I: I \in \calI_1 \cap \calI_2) = \{\mathbf{p} \in \mathbb{R}_{\ge 0}^U: \forall S \subseteq U, \mathbf{p}(S) \leq r_1(S), \mathbf{p}(S) \leq r_2(S)\}.
\]    
\end{theorem} 
That is, any \emph{fractional common independent set} is a convex combination of integral common independent sets. Below, we often consider \emph{min-cost} matroid intersection problems, in which we are also given a cost $\mathbf{c}:U \to \mathbb{R}_{\ge 0}$ for each element and we want to find the min-cost maximum common independent set. 
Using the matroid intersection polytope theorem, we next show that any nearly optimal fractional solution must be close to the unique optimal integral solution.


\begin{lemma}[Stability]
    \label{lem:stability}
    Let $\calM_1, \calM_2$ be matroids on the same ground set $U$, and let $\mathbf{c}:U \to \mathbb{Z}_{+}$ be the cost, bounded by $W$. Suppose there exists a unique min-cost maximum common independent set $S^*$ with size $R$ and cost $\mathbf{c}(S^*)=\OPT$; for any other maximum common independent set $S$ $\mathbf{c}(S) \geq \OPT+1$. 
    
    For all $\epsilon > 0$, if $\mathbf{p}$ is in the polytope of $\calM_1 \cap \calM_2$ with \[\mathbf{p}(U) \geq (1-\epsilon)R,\text{ and } \mathbf{c} \cdot \mathbf{p} \leq \OPT + \epsilon\]
    then we have $\|\mathbf{p}-\mathbf{1}_{S^*}\|_1 \leq \delta$, with $\delta = O(\epsilon \cdot R^3W)$.
\end{lemma}

\begin{proof}
    From the matroid intersection polytope theorem, we write $\mathbf{p} = \mathbb{E}[\mathbf{1}_I]$ for a random independent set $I$ taken in the convex combination. First, note that, since each $I$ in the convex combination has $|I| \leq R$, we get $\mathbb{P}[|I| < R] \leq \epsilon R$ and $\mathbb{P}[|I| = R] \geq 1-\epsilon R$. Let $q = \mathbb{P}[|I|=R, I \neq S^*]$. Since $S^*$ has cost $\OPT$ and any other $|I|=R$ has cost at least $\OPT+1$, we have
    \[
    \OPT+ \epsilon \geq \mathbf{c} \cdot \mathbf{p} \geq (1-\epsilon R-q) \OPT + q (\OPT+1).
    \]
    Therefore, $q \leq \epsilon R \cdot \OPT+\epsilon = O(\epsilon R \cdot \OPT) = O(\epsilon \cdot R^2W)$. Then, since each other common independent set $I$ has difference $\|\mathbf{1}_I - \mathbf{1}_{S^*}\|_1 \leq 2R$, we get $\|\mathbf{p}-\mathbf{1}_{S^*}\|_1 \leq (q+\epsilon R) \cdot 2R = O(\epsilon \cdot R^3W)$.
\end{proof}

\Cref{lem:stability} tells us that any fractional common independent set with large enough size and small enough cost will be approximately the min-cost independent set itself.

\paragraph{$k$-Intersection.} Next, we will use the definition of \emph{$k$-intersection}, from Gabow~\cite{gabow1995matroid}:

\begin{definition}[\cite{gabow1995matroid}] For a directed graph $G$ with a root $r$, $k$-intersection is defined from intersecting two matroids on the edge set:
\begin{itemize}
    \item $\mathcal{M}_1 = \mathcal{M}^k(G)$ is the $k$-fold graphic matroid on $E$ (with edge directions ignored), and
    \item $\mathcal{M}_2$ is the partition matroid whose independent sets contain at most $k$ edges in $\delta^-(v)$ for each vertex $v \neq r$.
\end{itemize}
The (min-cost) $k$-intersection problem asks us to find a (min-cost) $k$-intersection with maximum size in the graph. 
\end{definition}

When the maximum common independent edge set $H$ has size $k(n-1)$, we call $H$ a \emph{complete} $k$-intersection. A complete $k$-intersection $H$ can be decomposed into $k$ arborescences~\cite{gabow1995matroid}. The \emph{$k$-intersection polytope} is the matroid intersection polytope of $\mathcal{M}_1$ and $\mathcal{M}_2$.

By characterizations of $k$-fold graphic and partition matroids, a vector $\mathbf{p} \in [0,1]^E$ is in the $k$-intersection polytope if and only if:
\begin{itemize}
    \item $\mathbf{p}(E[S]) \le k(|S| - 1)$ for every nonempty vertex set $S \subseteq V$, and
    \item $\mathbf{p}(\delta^-(v)) \le k$ for any vertex $v \neq r$.
\end{itemize}

\subsection{Tree Exchange} Our algorithm also uses the following notion of \emph{symmetric tree exchange}\footnote{See e.g. Lemma 3.2.2 of~\cite{frank2011connections}.} as an important ingredient in the last part of our algorithm, which converts general trees into arborescences. 

\begin{lemma}[Symmetric tree exchange]\label{lem:exchange}
Let $T_1,T_2$ be disjoint spanning trees on the same vertex set $V$, and let $e \in T_1$ be an arbitrary edge. Then, there exists $f\in T_2$ such that both $T_1-e+f$ and $T_2-f+e$ are spanning trees.
\end{lemma}
In \Cref{sec:time-complexity}, we significantly strengthen \Cref{lem:exchange}, showing how to efficiently iteratively compute such exchanges using link-cut trees~\cite{sleator1983data,sleator1985self}. We will need this for our tree exchange algorithm.

\paragraph{Other Notations.} We say an event occurs \emph{with high probability (w.h.p.)} if it occurs with probability at least $1 - n^{-c}$ for any desired constant $c > 0$. For a finite ground set $U$ and a subset $S \subseteq U$, let $\mathbf{1}_S \in \{0,1\}^U$ denote the indicator vector of $S$, and we sometimes use $\mathbf{1}$ to abbreviate $\mathbf{1}_U$. For any vector $\bx \in \mathbb{R}^U$ and subset $S \subseteq U$, we write $\bx(S) = \bx \cdot \mathbf{1}_S =  \sum_{e \in S} \bx(e)$. Given a cost function $\bc : U \to \ZZ_{+}$, we usually write the cost as $\bc \cdot \bx = \sum_{e \in U} \bc(e) \bx(e)$.

\section{Computing Min-Cost Complete $k$-intersections}
\label{sec:k-inter}

In this section, we give our almost-linear time algorithm for min-cost complete $k$-intersections.
\kinter*

We use $\bc: E \to \ZZ^+$ to denote the cost on each edge, that every cost is bounded by a polynomially large $W$.
We may assume that there is a \emph{unique} min-cost complete $k$-intersection. Indeed, we can multiply every weight by a polynomial in $n$, and then add independent random offsets in the weights to break ties. Then, by \Cref{lem:isolation}, there exists a unique original min-cost $k$-intersection that is smallest in the newly added weights. We denote the \emph{unique} min-cost $k$-intersection by $H^*$, with optimal cost $\OPT= \bc \cdot \mathbf{1}_{H^*}$.

The following lemma comes from Lemma 3.1 in \cite{fleischmann2026directed}, and can be proved using the same flow network and replacing the max-flow call with a  min-cost flow call. 

\begin{lemma}[Support Mixing Flow, \cite{fleischmann2026directed}]\label{lem:new-flow-subroutine}
Let $T$ be an $r$-arborescence in a $k$-rooted connected graph $G$. Let $\bq = \mathbf{1}/k$. There exists a randomized algorithm constructing a \emph{fractional} flow $\bh$ and an \emph{integral} flow $\mathbf{f} : E \to \mathbb{Z}_{\geq 0}$ such that:
\begin{enumerate}[label = (\alph*)]
    \item $\forall e \in E$, $\bh(e) = 0$ or $\bh(e) = 1/k$, \label{cond:a}
    \item $\EE[\mathbf{f}] = \bh \leq \bq$, $\EE[\mathbf{c} \cdot \mathbf{f}] = \bc \cdot \bh \leq \OPT/k$, \label{cond:b}
    \item $\mathbf{f}(E) = \bh(E) = n-1$, and \label{cond:c}
    \item for all non-empty $S \subseteq V$ with $r \not\in S$, $(\mathbf{1}_T + \mathbf{f})(\delta^{-}(S)) \geq 2$. \label{cond:d}
\end{enumerate}
The algorithm uses one min-cost flow call to a graph of size $\widetilde{O}(m)$, plus $\widetilde{O}(m)$ additional time.
\end{lemma}



We also need the following primitive for efficiently decomposing graphs into disjoint arborescences.
\begin{theorem}[\cite{tarjan1976edge}] \label{thm:2-arbor-decomp}
Let $H = (V,E)$ be a directed graph and $s \in V$ fixed. There exists an $O(|E| \log |E|)$ time algorithm\footnote{Tarjan's algorithm actually has even better running-time, but we upper bound it by $O(|E| \log |E|)$ for simplicity.} for computing two edge-disjoint $s$-arborescences in $H$ if they exist.
\end{theorem}

With these two ingredients in hand, we consider an analogous tree sampling algorithm to \cite{fleischmann2026directed}; see \Cref{alg:tree-sampler1}.
\begin{algorithm}[h]
\LinesNotNumbered
\caption{Tree Sampling Algorithm}
\label{alg:tree-sampler1}

\begin{enumerate}[leftmargin=*]
        \item \label{step:flow}
        Apply \Cref{lem:new-flow-subroutine} to compute $\bh$ and $\textbf{f}$.
        \item \label{step:decomp}
        Let $G'$ be the multigraph with edge multiplicities
        $\mathbf{1}_T+\mathbf{f}$.
        Apply \Cref{thm:2-arbor-decomp} to partition its edges
        into two edge-disjoint $r$-arborescences, $T_1$ and $T_2$.
        \item Choose $i\in\{1,2\}$ uniformly at random and return 
        $T_i$.
        \end{enumerate}
\end{algorithm}

Our final algorithm for computing a complete $k$-intersection iterates \Cref{alg:tree-sampler1}. We use the following lemma to analyze the result of this procedure.
\begin{lemma}
    \label{lem:tree-sampler}
    Let $T'$ be the arborescence outputted by \Cref{alg:tree-sampler1} given an original arborescence $T$. We have 
    \[
    \EE[\mathbf{1}_{T'}] \leq \frac{\mathbf{1}_T + \bq}{2}, \text{ and } \EE[\bc \cdot \mathbf{1}_{T'}] \leq \frac{\bc \cdot \mathbf{1}_T + \OPT/k}{2}.
    \]
\end{lemma}

\begin{proof}
    For this, note that, since we sample $T_1$ or $T_2$ uniformly at random, we have:
\begin{align*}
\EE[\mathbf{1}_{T'}] &= \frac{1}{2} \EE[\mathbf{1}_{T_1} + \mathbf{1}_{T_2}] \\
&= \frac{1}{2} \left(\mathbf{1}_{T} + \EE[\mathbf{f}]\right) \\
&\leq \frac{\mathbf{1}_{T} + \bq}{2},
\end{align*}
and, similarly,
\begin{align*}
\EE[\bc \cdot \mathbf{1}_{T'}] &= \frac{1}{2} \EE[\bc \cdot \mathbf{1}_{T_1} + \bc \cdot \mathbf{1}_{T_2}] \\
&= \frac{1}{2} \left(\bc \cdot \mathbf{1}_{T} + \EE[\bc \cdot \mathbf{f}]\right) \\
&\leq \frac{\bc \cdot \mathbf{1}_{T} + \OPT/k}{2}.
\end{align*}
In each case, the last inequalities use \Cref{lem:new-flow-subroutine}\ref{cond:b}.
\end{proof}

Starting from any arborescence $T_0$, apply the tree sampling algorithm for $t$ rounds with fresh randomness and get a tree $T_t$. By repeatedly applying \Cref{lem:tree-sampler}, this gives
\[
  \mathbf p_t:=\EE[\mathbf1_{T_t}]
  \leq (1-2^{-t})\bq+2^{-t}\mathbf1_{T_0} = (1-2^{-t})(\mathbf1_E/k)+2^{-t}\mathbf1_{T_0} \leq (1/k+2^{-t}) \mathbf1_{E}, \text{ and}
\]
\[
    \mathbf \bc \cdot \mathbf p_t:=\EE[\bc \cdot \mathbf1_{T_t}]
    \leq (1-2^{-t})(\OPT/k)+2^{-t}(\bc \cdot \mathbf1_{T_0}).
\]

We next show that $k\mathbf p_t$ is very close to $\mathbf1_{H^*}$. We aim to use \Cref{lem:stability} to bound the difference. To do this, we first observe that, although $k \mathbf p_t$ may not belong to the $k$-intersection polytope, scaling it down slightly does yield a vector in the polytope.

\begin{lemma}
    Define $\alpha := (1+k \cdot 2^{-t})^{-1}$. Then, $\bp := \alpha k \bp_t$ is in the $k$-intersection polytope.
\end{lemma}

\begin{proof} 
     Note that, by the definition of $\alpha$ and the upper bound on $\bp_t$, we have $\bp \in [0,1]^E$; this is the only place we will need the scaling $\alpha$. Now we use the condition from Edmonds' matroid intersection polytope theorem, \Cref{thm:matroid-intersection-polytope}, and the characterization of $k$-intersection. For the partition matroid, it suffices to check that $\bp(\delta^{-}(v)) \leq k$ for each $v \neq r$. Observe that $\bp(\delta^{-}(v)) \leq k \bp_t(\delta^{-}(v)) = k\EE[\mathbf1_{T_t}(\delta^-(v))]= k \EE[1] = k$.  
     For the $k$-fold graphic matroid, let $S \subseteq V$ be nonempty. Since every tree $T_t$ has at most $|S|-1$ edges inside $S$, we have $\bp(E[S]) \leq k\bp_t(E[S]) = k\EE[\mathbf1_{T_t}(E[S])] \leq k(|S|-1)$.
\end{proof}





We now apply \Cref{lem:stability} to the vector $\mathbf p$, which lies in the $k$-intersection polytope as required for the statement of the lemma. Here the maximum common independent set size is $R = k(n-1)$ since $G$ contains a complete $k$-intersection. We then have:
\[\bone \cdot \mathbf p = \bone \cdot (\alpha k \mathbf p_t) = \alpha k \EE[\bone \cdot \bone_{T_t}] = \alpha k(n-1) = \alpha R,\]
\[
\bc \cdot \mathbf p \le \bc \cdot (k \mathbf p_t) \le (1 - 2^{-t})\OPT + 2^{-t} k (\bc \cdot \mathbf{1}_{T_0}) \le \OPT + 2^{-t} k (\bc \cdot \mathbf1_{T_0}).
\]
Since $\bc \cdot \mathbf1_{T_0}$ is polynomial in $n$, by choosing $t = O(\log n)$ (with a sufficiently large constant), for any constant $c > 0$ and $\epsilon = 1/n^{c}$ we can ensure that $\alpha \ge 1 - \epsilon$ and $2^{-t} k (\bc \cdot \mathbf 1_{T_0}) \le \epsilon$, and thus
\[
\mathbf 1 \cdot \mathbf p \ge (1 - \epsilon)R, \quad \text{and} \quad \bc \cdot \mathbf p \le \OPT + \epsilon.
\]

By \Cref{lem:stability}, we obtain $\|\bp - \bone_{H^*}\|_1 \le \delta$, where $\delta = O(\epsilon \cdot R^3 W)$. In particular, for any edge $e \notin H^*, \mathbf p(e) \le \|\mathbf p -\mathbf 1_{H^*}\|_1 \le \delta$. Recall that $\mathbf p = \alpha k \mathbf p_t$ and $\mathbf p_t(e) = \EE[\bone_{T_t}(e)]$. Therefore, for every $e \notin H^*$, we have $\EE[\bone_{T_t}(e)] = \mathbf p(e)/(\alpha k) \le \delta / (\alpha k)$. By a union bound over $e \not\in H^*$, this means $T_t \subseteq H^*$ with high probability.

Finally, we look at the fractional flow $\bh_{t}$ used in round $t$ to compute $T_t$. We claim that $\bh_t$ reveals $H^*$, so $H^*$ can be recovered from $\bh_t$ directly.\footnote{From our discussion of $\bp_t$, one might hope to just round the vector to recover $H^*$. However, note that we do not compute $\bp_t$ explicitly in our algorithm, nor is it clear how to do so. Instead, we appeal to the fractional flow $\bh_t$.} From \Cref{alg:tree-sampler1}, conditioned on $T_{t-1}$ and $\bh_t$, we have $\EE[\mathbf 1_{T_t}] = \frac{1}{2}(\mathbf{1}_{T_{t-1}} + \bh_t)$. Therefore, $\EE[\mathbf 1_{T_t}] \ge \frac{1}{2}\EE[\bh_t]$. Since $\bh_t(e) \in \{0, 1/k\}$ for every $e \in E$, by \Cref{lem:new-flow-subroutine}\ref{cond:a}, we have $\PP[\bh_t(e) \ne 0] = k \cdot \EE[\bh_t(e)] \leq 2k\EE[\mathbf 1_{T_t}(e)] \leq 2\delta/\alpha$ for each $e \notin H^*$. Therefore, by a union bound, with high probability we have $\bh_t(e) = 0$ for every $e \notin H^*$. Conditioned on this, because $H^*$ has $k(n-1)$ edges, \Cref{lem:new-flow-subroutine}\ref{cond:c} and \Cref{lem:new-flow-subroutine}\ref{cond:a} give
\[
n - 1 = \bh_t(E) = \bh_t(H^*) \le \frac{1}{k}|H^*| = \frac{1}{k} \cdot k(n-1) = n - 1.
\]
For equality to hold, we must have $\bh_t(e) = 1/k$ for every $e \in H^*$. Therefore, $\bh_t = \bone_{H^*}/k$ with high probability, and we can directly read $H^* = \{e \in E : \bh_t(e) = \mathbf 1/k\}$ from $\bh_t$. The algorithm runs in $t = O(\log m)$ rounds of \Cref{alg:tree-sampler1}, which takes $m^{1+o(1)}$ time in total. Therefore, Theorem~\ref{thm:k-inter} holds.
\section{Splitting a Union of Trees}
\label{sec:split}


As the next step towards our main arborescence packing result, \Cref{thm:main-result}, we show how to efficiently decompose a complete $k$-intersection $H$ into $k$ disjoint trees. Here we view the whole graph $H$ as undirected, so each tree we get may not be an arborescence in the original graph:

\treesplit*

In fact, we deduce \Cref{cor:tree-split} from our more general tree-packing result:
\treepack*
In this more general setting, $H$ has \emph{at least} $k(n-1)$ edges and \emph{contains} a packing of $k$ trees. Instead of splitting $H$ into disjoint spanning trees in one step, we iterate the following partition subroutine:

\begin{theorem}
\label{thm:split}
    Let $k_1,k_2 \in \ZZ_{\geq 0}$ and $k=k_1+k_2$. Given an undirected graph $H$ that contains a union of $k$ spanning trees, together with two cost functions $\bc_1,\bc_2: E(H) \to \ZZ_{+}$ bounded by polynomially large $W$, there is a randomized algorithm that packs two edge-disjoint subgraphs $H_1,H_2 \subseteq H$ such that: $H_1$ is a union of $k_1$ spanning trees, $H_2$ is a union of $k_2$ spanning trees, and $\bc_1(H_1) + \bc_2(H_2)$ is minimized. The algorithm runs in $m^{1+o(1)}$ time and succeeds with high probability.
\end{theorem}

We can easily deduce Theorem~\ref{thm:k-trees} from \Cref{thm:split}: We take $\bc_1 = \bc_2$ as the cost of all edges in the original graph, let $k_1 = \lceil k/2 \rceil$, $k_2 = \lfloor k/2 \rfloor$ and apply \Cref{thm:split}. Suppose we have obtained $H_1,H_2$ as unions of $k_1,k_2$ trees respectively, then $H_1 \cup H_2$ will serve as the min-cost union of $k$ trees.

Since $H_1,H_2$ are both unions of trees, we can recurse on them and perform \Cref{thm:split}. The recursion will continue partitioning them, until each resulting graph is a single tree. There are $O(\log k)$ layers of recursion, and in each layer, all graphs we recurse on will form a partition of $H$, so the total number of edges in those graphs is $m$ and the total time in each layer is still $m^{1+o(1)}$. By adding up all $O(\log k)$ layers of recursion we get Theorem~\ref{thm:k-trees}. Therefore, below we focus on proving Theorem~\ref{thm:split}.

\subsection{A Matroid Intersection Problem for Packing}

The edge partition required by Theorem~\ref{thm:split} can be modeled as a matroid intersection problem. Consider a ground set defined by $U = \cup_{e\in H} \{e_1, e_2\}$, where we have two elements $e_1,e_2$ corresponding to each $e$: For each $S \subseteq U$, we interpret $e_1 \in S$ as signifying $e \in H_1$, and $e_2 \in S$ as meaning $e \in H_2$. We will enforce that at most one of the two elements belongs to an independent $S$ in the intersection. Therefore, each subset $S \subseteq U$ can be viewed as an assignment of every edge $e$ into graphs $H_1$ and $H_2$. By this correspondence, we can also give costs $\bc:U \to \ZZ_+$ for each element in $U$ corresponding to $\bc_1$ and $\bc_2$, by letting $\bc(e_i) = \bc_i(e)$.

Formally, we let $\calM_1$ be a direct sum of a $k_1$-fold graphic matroid on $\{e_1: e \in H\}$ and a $k_2$-fold graphic matroid on $\{e_2: e \in H\}$. This describes the fact that $H_1$ and $H_2$ decompose into $k_1$ and $k_2$ spanning trees, respectively. We also let $\calM_2$ be a partition matroid with a part $\{e_1,e_2\}$ of capacity $1$ for every edge $e \in H$. This describes the fact that $H_1,H_2$ are edge-disjoint. Given that $H$ contains $k=k_1+k_2$ edge-disjoint spanning trees, we know $\calM_1$ and $\calM_2$ have a common independent set with maximum size $k(n-1)$, and finding such a common independent set $S$ directly gives a partition of $H$. 

By Lemma~\ref{lem:isolation}, we assume that there exists a unique min-cost maximum common independent set $S^*$ in $\calM_1 \cap \calM_2$ with cost $\bc(S^*) = \OPT$ (and still with every cost in $1,\ldots, W$ for some polynomially large $W$), corresponding to a min-cost way to split $H$ into $H_1^*$ and $H_2^*$ such that $\bc_1(H_1^*) + \bc_2(H_2^*) = \OPT$. We summarize our matroid intersection problem in the following observation.

\begin{observation}[A Matroid Intersection Problem]
    Consider a ground set $U = \cup_{e\in H} \{e_1, e_2\}$ with cost function $\bc$ corresponding to $\bc_1,\bc_2$. Let $\calM_1$ be the direct sum of a $k_1$-fold graphic matroid and a $k_2$-fold graphic matroid, and $\calM_2$ be a partition matroid, as defined above. Then, finding a min-cost packing $\{H_1^*,H_2^*\}$ corresponds to finding a min-cost maximum common independent set $S^*$ in $\calM_1 \cap \calM_2$ with $\bc(S^*) = \OPT$.
\end{observation}

\subsection{Mixing Steps}
Similarly to \Cref{sec:k-inter} and \cite{fleischmann2026directed}, we proceed by iterating a flow subroutine to contract the marginal distributions of certain ``guide'' spanning trees. We show that, after iterating this process for $O(\log^2 n)$ rounds, we can then read off $H_1^*$ and $H_2^*$ from the computed flow using \Cref{lem:stability}, just as in  \Cref{sec:k-inter}. However, unlike in the previous applications, this time we maintain \emph{two} spanning trees, since there are now two target objects, the subgraphs $H_1^*$ and $H_2^*$. 

\begin{restatable}[Support Mixing Flow]{restatelem}{splitsub}\label{lem:split-subroutine}
Let $T_1,T_2$ be two spanning trees. There exists a randomized algorithm constructing two \emph{fractional} flows $\mathbf{h}_i : E \to \mathbb{R}_{\geq 0}$ and two rounded \emph{integral} flows $\mathbf{f}_i : E \to \mathbb{Z}_{\geq 0}$ such that for $i \in \{1,2\}$ and a fixed parameter $\ell = O(\log n)$:
\begin{enumerate}[label = (\alph*)]
    \item For all edges $e \in H$, $\mathbf{h}_i(e) =0$ or $\mathbf{h}_i(e) =1/k_i$, and $\EE[\mathbf{f}_i] = \mathbf{h}_i \leq \mathbf{1}/k_i$.\label{cond:split-a}
    \item $\mathbf{f}_i(E) = \mathbf{h}_i(E) = n-1$. \label{cond:split-b}
    \item Let $F_i$ be the edge set such that $\mathbf{1}_{F_i} = \mathbf{f}_i$. Then, $(\ell - 1) T_i + F_i$ decomposes into $\ell$ trees. \label{cond:ell}
\end{enumerate}

Moreover, $\mathbf{h}_i$ and $\mathbf{f}_i$ satisfy:

\begin{enumerate}[label = (\alph*),resume]
    \item $k_1\mathbf{h}_1 + k_2\mathbf{h}_2 \leq \mathbf{1}$, and \label{cond:split-partition}
    \item $\sum_{i=1}^2 k_i\EE[\bc_i \cdot \mathbf{f}_i] = \sum_{i=1}^2 k_i \bc_i \cdot  \mathbf{h}_i \leq \OPT$. \label{cond:split-cost}
\end{enumerate}
The algorithm uses one min-cost flow call to a graph of size $O(m)$, plus $\widetilde{O}(m)$ additional time.
\end{restatable}
Before constructing the flow network to prove \Cref{lem:split-subroutine}, we show how to apply it to conclude \Cref{thm:split}. The following efficient sparse tree-packing subroutine will be useful.
\begin{theorem}[\cite{arkhipov2026faster,zhou2026minimum}] \label{thm:l-tree-decomp}
Given $\ell = O(\log n)$ and a graph $G$ as a union of $\ell$ trees, one can decompose $G$ into $\ell$ trees explicitly, in $m^{1+o
(1)}$ time.
\end{theorem}

With these two subroutines in place, our tree sampling algorithm again has the same form as \cite{fleischmann2026directed}; see \Cref{alg:split-sampler}.
\begin{algorithm}[h]
\LinesNotNumbered
\caption{Tree sampling given two guide trees $T_1,T_2$}
\label{alg:split-sampler}
\begin{enumerate}[leftmargin=*]
        \item 
        Apply \Cref{lem:split-subroutine} to compute $\bh_i$ and $\textbf{f}_i$.
        \item 
        For $i=1,2$, let $G_i = (\ell-1)T_i+F_i$ as in \Cref{lem:split-subroutine}\ref{cond:ell}.
        \item For $i=1,2$, apply \Cref{thm:l-tree-decomp} to partition edges in $G_i$
        into $\ell$ edge-disjoint trees, and randomly choose one of them as $T_i'$. Return $T_1'$ and $T_2'$.
\end{enumerate}
\end{algorithm}

Observe the following basic property of the trees outputted after each iteration of \Cref{alg:split-sampler}.
\begin{lemma}
    \label{lem:split-sampler}
    Let $T_1',T_2'$ be the trees outputted by \Cref{alg:split-sampler} given original guide trees $T_1,T_2$. For $i=1,2$, we have:
    \[
    \EE[\mathbf{1}_{T_i'}] = \frac{(\ell-1) \mathbf{1}_{T_i} + \mathbf{h}_i}{\ell}.
    \]
\end{lemma}

\begin{proof}
    From \Cref{alg:split-sampler} we have:
    \[\EE[\mathbf{1}_{T_i'}] = \frac{1}{\ell}\EE [\mathbf{1}_{(\ell-1){T_i} + {f}_i}] = \frac{(\ell-1) \mathbf{1}_{T_i} + \EE[\mathbf{f}_i]}{\ell} = \frac{(\ell-1) \mathbf{1}_{T_i} + \mathbf{h}_i}{\ell}. \qedhere\]
\end{proof}

Recall that we have formalized the splitting problem as a matroid intersection problem on ground set $U = \bigcup_{e \in H} \{e_1, e_2\}$ and $\calM_1, \calM_2$. Our full algorithm for \Cref{thm:split} starts from two arbitrary spanning trees $T_1^{(0)}, T_2^{(0)}$ in $H$ as our initial guide trees and iteratively applies \Cref{alg:split-sampler} over $O(\log^2 n)$ rounds. At the end, we output the support of the flows $\bh_i$ as our subgraphs $H_i$.

To analyze this algorithm, define the guide trees in round $t$ to be $T_1^{(t)}, T_2^{(t)}$. Also define the vector $\mathbf{p}_t$ on $U$ by $\mathbf{p}_t(e_i) = k_i\EE[\mathbf{1}_{T_i^{(t)}}(e)]$. Then, $\mathbf{p}_t$ is a scaled probability vector that indicates the probability of $e \in T_i^{(t)}$ for $i=1,2$. Like in \Cref{sec:k-inter}, we wish to show that, after a very small scaling $\alpha$, $\bp_t$ satisfies the conditions of \Cref{lem:stability}. First, we show that $\bp_t$ is almost bounded by $\bone$. 
\begin{lemma}
    \label{lem:split-upper}
    For every edge $e \in E$, 
    \[
    \mathbf{p}_t(e_1) + \mathbf{p}_t(e_2) = k_1\EE[\mathbf{1}_{T_1^{(t)}}(e)] +k_2\EE[\mathbf{1}_{T_2^{(t)}}(e)] \leq 1 + \left(\frac{\ell-1}{\ell}\right)^tk.
    \]
\end{lemma}

\begin{proof}
    The first equality is by definition. For the inequality, in one step from \Cref{lem:split-sampler} we have:
    \begin{align*}
        \mathbf{p}_t(e_1) + \mathbf{p}_t(e_2) &= k_1\EE[\mathbf{1}_{T_1^{(t)}}(e)] +k_2\EE[\mathbf{1}_{T_2^{(t)}}(e)]\\ 
        &= \frac{(\ell-1)}{\ell} \EE[k_1\mathbf{1}_{T_1^{(t-1)}}(e) + k_2\mathbf{1}_{T_2^{(t-1)}}(e)] + \frac{1}{\ell} \EE[k_1\mathbf{h}_1(e) + k_2\mathbf{h}_2(e)] \\
        &= \frac{\ell-1}{\ell} (\mathbf{p}_{t-1}(e_1) + \mathbf{p}_{t-1}(e_2)) + \frac{1}{\ell}\EE[k_1\mathbf{h}_1(e) + k_2\mathbf{h}_2(e)]\\ 
        &\leq \frac{\ell-1}{\ell} (\mathbf{p}_{t-1}(e_1) + \mathbf{p}_{t-1}(e_2)) + \frac{1}{\ell}.
    \end{align*}
    The last step is from \Cref{lem:split-subroutine}\ref{cond:split-partition}, which holds unconditionally on the choice of $T_i^{(t-1)}$. Finally, since $\mathbf{p}_0(e_1) + \mathbf{p}_0(e_2) \leq k_1+k_2 = k$ by definition, by telescoping the above inequality we can achieve the lemma.
\end{proof}

So, by \Cref{lem:split-upper} if we define $\alpha := (1 + (\frac{\ell-1}{\ell})^tk)^{-1}$, then $\alpha\mathbf{p}_t$ is in the polytope of the partition matroid $\calM_2$. We also note that $\alpha\mathbf{p}_t$ is in the polytope of $\calM_1$ as well, because $\alpha\mathbf{p}_t$ is defined as a linear combination of trees. Namely, for any vertex subset $S \subseteq V$ and $i=1,2$, we have $\sum_{e \in H[S]} \alpha\mathbf{p}_t(e_i) = \alpha k_i\EE[\sum_{e \in H[S]} \mathbf{1}_{T_i^{(t)}}(e)] \leq \alpha k_i(|S|-1) \leq k_i(|S|-1)$.

Therefore, the vector $\mathbf{p} := \alpha\mathbf{p}_t$ is in the polytope of $\calM_1 \cap \calM_2$. The last ingredient we need to apply \Cref{lem:stability} is a guarantee that $\mathbf{p}$ is very close to the min-cost maximum common independent set $S^*$ in $\calM_1 \cap \calM_2$:

\begin{lemma}
    \label{lem:split-cost}
    For the final vector $\mathbf{p}_t$, 
    \[
    \mathbf{1} \cdot \mathbf{p}_t = k(n-1), \text{ and } \bc \cdot \mathbf{p}_t \leq \OPT + \left(\frac{\ell-1}{\ell}\right)^t(\bc \cdot \mathbf{p}_0).
    \]
\end{lemma}

\begin{proof}
    We have $\mathbf{1} \cdot \mathbf{p}_t = \mathbf{1} \cdot k_1\EE[\mathbf{1}_{T_1^{(t)}}] +  \mathbf{1} \cdot k_2\EE[\mathbf{1}_{T_2^{(t)}}] = (k_1+k_2)(n-1) = k(n-1)$. For the costs we write:
    \begin{align*}
        \bc \cdot \mathbf{p}_t &= \bc_1 \cdot k_1\EE[\mathbf{1}_{T_1^{(t)}}] +  \bc_2 \cdot k_2\EE[\mathbf{1}_{T_2^{(t)}}] \\ 
        &= \frac{(\ell-1)}{\ell} \Big(\bc_1 \cdot k_1\EE[\mathbf{1}_{T_1^{(t-1)}}] + \bc_2 \cdot k_2\EE[\mathbf{1}_{T_2^{(t-1)}}]\Big) + \frac{1}{\ell} \EE[\bc_1 \cdot k_1\mathbf{h}_1 + \bc_2 \cdot k_2\mathbf{h}_2] \\
        &\leq \frac{\ell-1}{\ell} (\bc \cdot \mathbf{p}_{t-1}) + \frac{\OPT}{\ell}.
    \end{align*}
    The last step is from \Cref{lem:split-subroutine}\ref{cond:split-cost}, which holds unconditionally on the choice of $T_i^{(t-1)}$. The lemma follows by iterating the above inequality $t$ times.
\end{proof}

We apply \Cref{lem:stability} for the vector $\mathbf{p} = \alpha \mathbf{p}_t$. Here the maximum common independent set size is $R = k(n-1)$ since $H$ contains $k$ edge-disjoint spanning trees. Since $\alpha = (1 + (\frac{\ell-1}{\ell})^tk)^{-1}$ and $\bc \cdot \mathbf{p} \leq \bc \cdot \mathbf{p}_t \leq \OPT + (\frac{\ell-1}{\ell})^t(\bc \cdot \mathbf{p}_0)$, by choosing $t = O(\log^2 n)$ (with a large enough constant), for any constant $c$ and $\epsilon = 1/n^c$ one can obtain $\alpha \geq (1-\epsilon)$ and $(\frac{\ell-1}{\ell})^t(\bc \cdot \mathbf{p}_0) \leq \epsilon$, thus
\[
    \mathbf{1} \cdot \mathbf{p} \geq (1-\epsilon)R, \text{ and } \bc \cdot \mathbf{p} \leq \OPT + \epsilon.
\]
By \Cref{lem:stability}, $\|\mathbf{p}-\mathbf{1}_{S^*}\|_1 \leq \delta$, with $\delta = O(\epsilon \cdot R^3W)$. That implies, for $e_i \notin S^*$, $\mathbf{p}(e_i) \leq \delta$. Recall that the vector $\mathbf{p} = \alpha \mathbf{p}_t$ and $\mathbf{p}_t(e_i) = k_i\EE[\mathbf{1}_{T_i^{(t)}}(e)]$. Therefore, for $e_i \notin S^*$, $\EE[\mathbf{1}_{T_i^{(t)}}(e)] \leq \delta/(\alpha k_i)$. So, by a union bound, with high probability $T_1^{(t)} \subseteq H_1^*$ and $T_2^{(t)} \subseteq H_2^*$.

To obtain $H_1^*$ and $H_2^*$, we once again look at the two fractional flows $\mathbf{h}_i^{(t)}$ that we use to compute $T_i^{(t)}$.\footnote{Note that, similarly to in \Cref{sec:k-inter}, we compute $\bh_i$ explicitly in our algorithm, but not $\mathbf{p}_i$.} We claim that the support of $\mathbf{h}_i^{(t)}$ is exactly $H_i^*$, and thus each $H_i^*$ can be computed by directly looking at the fractional mixing flows. Indeed, from \Cref{lem:split-sampler}, we have $\EE[\mathbf{1}_{T_i^{(t)}}] = ({(\ell-1) \mathbf{1}_{T_i^{(t-1)}} + \mathbf{h}_i})/{\ell}$ and $\mathbf{h}_i$ only takes values $1/k_i$ or $0$ from \Cref{lem:split-subroutine}\ref{cond:split-a}, so, with high probability for any $e \notin H_i^*$, $\mathbf{h}_i(e) = 0$. 

In this case, since $H_i^*$ has $k_i(n-1)$ edges, we know $n-1 = \mathbf{h}_i(E) = \mathbf{h}_i(H_i^*) \leq (1/k_i)(k_i(n-1)) = n-1$. Therefore, to ensure equality, for any $e \in H_i^*$, $\mathbf{h}_i(e) = 1/k_i$. So, $\mathbf{h}_i^{(t)} = \bone_{H_i^*}/k_i$ with high probability, and we can directly read both $H_i^*$ from $\mathbf{h}_i^{(t)}$, yielding \Cref{thm:split}.

\subsection{A Flow Network Given a Tree $T$}
For the rest of this section, we prove \Cref{lem:split-subroutine}.
We first show a directed flow network $\calG(T)$ parametrized by a single spanning tree $T$ that acts as a part of our final network construction. 

We want to capture the key property \Cref{lem:split-subroutine}\ref{cond:ell} using flow constraints. Let $F$ be an edge set of size $n-1$, by the Nash-Williams theorem~\cite{tutte1961problem,nash1961edge}, $F+(\ell-1)T$ can be decomposed into $\ell$ spanning trees if and only if
\[
\forall \varnothing \subsetneq S \subseteq V, \quad |F[S]|+ (\ell-1)|T[S]|\leq\ell(|S|-1).
\]
Suppose that $T[S]$ has $b$ connected components (i.e., $|T[S]|=|S|-b$). This can be rewritten as
\[
\forall \varnothing \subsetneq S \subseteq V, \quad |F[S]|\leq |T[S]|+\ell(b-1).
\]
Roughly, we want to charge each edge in $F[S]$ to a distinct edge in $T[S]$, with at most $\ell(b-1)$ exceptions. In the simplest case where $b=1$ (meaning that $T[S]$ is connected), we could ensure this by having the flow network match each edge $(u,v)\in F$ to an edge on $P_T(u,v)$, where $P_T(u,v)$ is the path between $u$ and $v$ in $T$. This captures the setting in \cite{fleischmann2026directed}.

\begin{figure}[H]
    \centering
    \begin{tikzpicture}[line cap=round,line join=round]
  \input{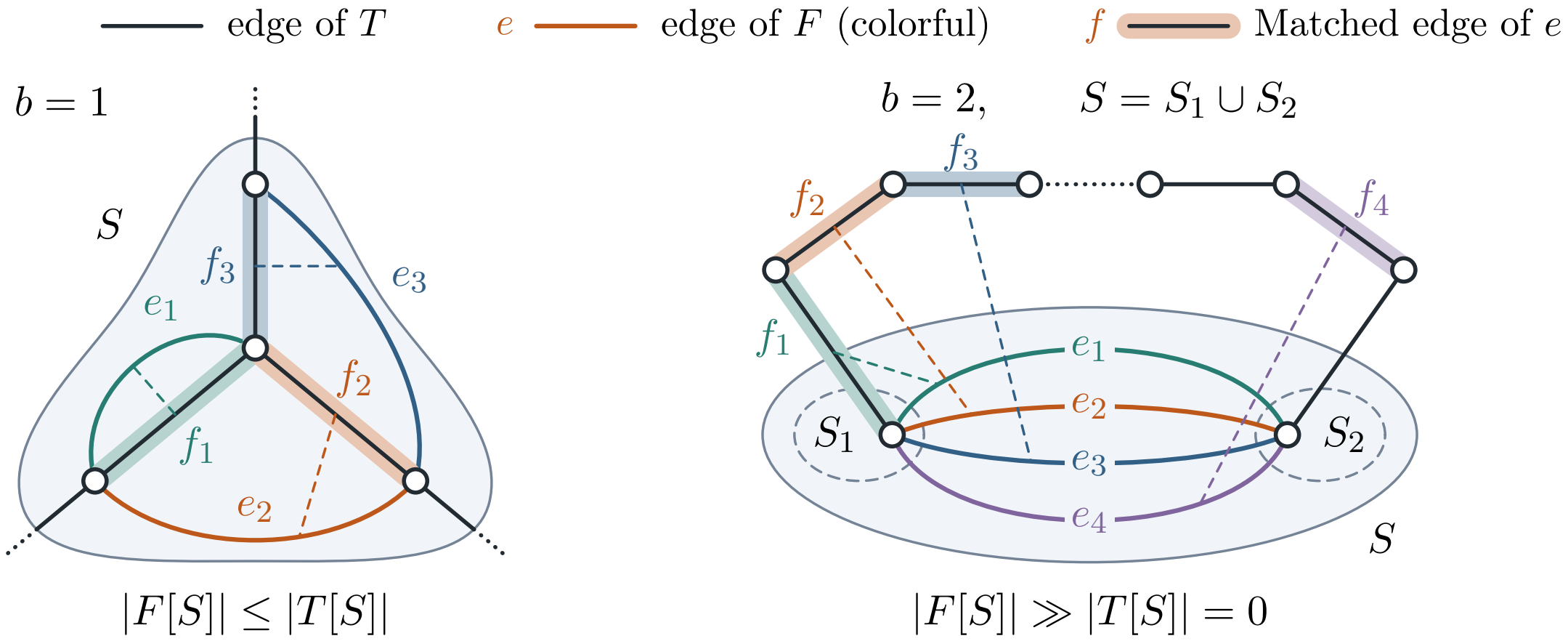}

  \draw[tree edge] (1.26,5.48) -- (2.16,5.48);
  \node[anchor=west,font=\small] at (2.26,5.48) {edge of $T$};
  \node[anchor=east,font=\small,routeink] at (5.14,5.48) {$e$};
  \draw[extra,routeink] (5.21,5.48) -- (6.11,5.48);
  \node[anchor=west,font=\small] at (6.21,5.48) {edge of $F$ (colorful)};
  \node[anchor=east,font=\small,routeink] at (10.54,5.48) {$f$};
  \draw[mark edge,routeink!34] (10.61,5.48) -- (11.51,5.48);
  \draw[tree edge] (10.61,5.48) -- (11.51,5.48);
  \node[anchor=west,font=\small] at (11.61,5.48) {Matched edge of $e$};

  \draw[set outline] (2.65,4.46)
    .. controls (3.16,4.46) and (3.41,3.56) .. (3.84,2.95)
    .. controls (4.2,2.43) and (4.94,1.78) .. (4.78,1.14)
    .. controls (4.63,0.56) and (3.67,0.61) .. (2.65,0.61)
    .. controls (1.63,0.61) and (0.67,0.56) .. (0.52,1.14)
    .. controls (0.36,1.78) and (1.1,2.43) .. (1.46,2.95)
    .. controls (1.89,3.56) and (2.14,4.46) .. (2.65,4.46);
  \draw[tree edge] (2.65,4.65) -- (2.65,2.55);
  \draw[continuation] (2.65,4.65) -- (2.65,4.91);
  \draw[tree edge] (2.65,2.55) -- (0.66,0.9);
  \draw[continuation] (0.66,0.9) -- (0.35,0.643);
  \draw[tree edge] (2.65,2.55) -- (4.64,0.9);
  \draw[continuation] (4.64,0.9) -- (4.95,0.643);
  \draw[extra,treeteal] (1.19,1.34) .. controls (0.95,2.17) and (1.96,2.97) .. (2.65,2.55);
  \draw[extra,routeink] (1.19,1.34) .. controls (1.86,0.62) and (3.44,0.62) .. (4.11,1.34);
  \draw[extra,treeblue] (2.65,4.04) .. controls (3.35,3.54) and (4.35,2.3) .. (4.11,1.34);

  \draw[mark edge,treeteal!34] (1.259,1.397) -- (2.581,2.493);
  \draw[tree edge] (1.19,1.34) -- (2.65,2.55);
  \draw[match,treeteal] (1.92,1.945) -- (1.534,2.387);
  \draw[mark edge,routeink!34] (2.719,2.493) -- (4.041,1.397);
  \draw[tree edge] (2.65,2.55) -- (4.11,1.34);
  \draw[match,routeink] (3.38,1.945) -- (3.05,0.831);
  \draw[mark edge,treeblue!34] (2.65,2.64) -- (2.65,3.95);
  \draw[tree edge] (2.65,2.55) -- (2.65,4.04);
  \draw[match,treeblue] (2.65,3.295) -- (3.43,3.295);
  \draw[tree dot] (2.65,4.04) circle[radius=0.106cm];
  \draw[tree dot] (2.65,2.55) circle[radius=0.106cm];
  \draw[tree dot] (1.19,1.34) circle[radius=0.106cm];
  \draw[tree dot] (4.11,1.34) circle[radius=0.106cm];
  \node[treeteal] at (1.80,2.91) {$e_1$};
  \node[treeteal] at (2.12,1.66) {$f_1$};
  \node[routeink] at (2.65,1.08) {$e_2$};
  \node[routeink] at (3.55,2.27) {$f_2$};
  \node[treeblue] at (4.06,3.17) {$e_3$};
  \node[treeblue] at (2.31,3.30) {$f_3$};
  \node at (1.32,3.68) {$S$};
  \node at (0.89,4.8) {$b=1$};

  \begin{scope}[shift={(10.25,1.76)}]
    \draw[set outline] (0,0) ellipse[x radius=2.98cm,y radius=1.16cm];
    \foreach \i/\side in {1/-1,2/1} {
      \draw[setink,densely dashed,line width=.65pt]
        (2.10*\side,0) ellipse[x radius=.59cm,y radius=.42cm];
      \node at (2.32*\side,0) {$S_{\i}$};
    }
    \node at (2.66,-.94) {$S$};
    \node at (0,3.04) {$b=2,\qquad S=S_1\cup S_2$};

    \foreach \i/\ink/\dx/\h/\pos in {1/treeteal/1.40/.78/.18,2/routeink/.97/.26/.23,
                                3/treeblue/.97/-.26/.37,4/treepurple/1.40/-.78/.72} {
      \draw[extra,\ink] (-1.80,0) .. controls (-\dx,{4*\h/3})
        and (\dx,{4*\h/3}) .. (1.80,0)
        coordinate[pos=\pos] (match\i)
        node[midway,text=\ink,fill=setfill,inner sep=1.5pt] {$e_{\i}$};
    }
    \foreach \side in {-1,1} {
      \coordinate (v\side) at (1.80*\side,0);
      \coordinate (w\side) at (2.86*\side,1.50);
      \coordinate (x\side) at (1.79*\side,2.28);
      \coordinate (y\side) at (.55*\side,2.28);
    }
    \draw[mark edge,treeteal!34] (v-1) -- (w-1);
    \draw[mark edge,routeink!34] (w-1) -- (x-1);
    \draw[mark edge,treeblue!34] (x-1) -- (y-1);
    \draw[mark edge,treepurple!34] (x1) -- (w1);
    \draw[continuation] (y-1) -- (y1);
    \foreach \side in {-1,1} {
      \draw[tree edge] (v\side) -- (w\side) -- (x\side) -- (y\side);
      \foreach \letter in {v,w,x,y}
        \draw[tree dot] (\letter\side) circle[radius=.106cm];
    }
    \node[treeteal] at (-2.88,.88) {$f_1$};
    \node[routeink] at (-2.57,2.15) {$f_2$};
    \node[treeblue] at (-1.17,2.57) {$f_3$};
    \node[treepurple] at (2.57,2.15) {$f_4$};
    \draw[match,treeteal] (-2.33,.75) -- (match1);
    \draw[match,routeink] (-2.325,1.89) -- (match2);
    \draw[match,treeblue] (-1.17,2.28) -- (match3);
    \draw[match,treepurple] (2.325,1.89) -- (match4);
  \end{scope}

  \node at (2.65,0.13) {$|F[S]|\leq|T[S]|$};
  \node at (10.25,0.13) {$|F[S]|\gg|T[S]|=0$};
\end{tikzpicture}
    \caption{The matching scheme for $b=1$ and a problematic case for using that charging scheme for $b =2$. The connected components of $T[S]$ in the latter example are two singleton vertices with no edge in $T$ between them. This charging scheme permits many parallel edges between $S_1$ and $S_2$ in $F[S]$, each charging to an edge in $T$ in its fundamental path outside of $S$.}
    \label{fig:charging-problem}
\end{figure}

However, for $b=2$, suppose that $S=S_1\cup S_2$, where $S_1$ and $S_2$ are the two connected components of $T[S]$. The same charging scheme no longer works, namely because edges $e \in F[S]$ no longer must have $P_T(e) \subseteq T[S]$. Indeed, suppose there are many edges $(u_1,v_1),(u_2,v_2),\ldots\in F$ crossing from $S_1$ to $S_2$. They can be matched to distinct edges on $P_T(u_1,v_1)\setminus E(T[S])$, of which there can be far more than $\ell(b-1)$. See \Cref{fig:charging-problem}.



The previous charging argument breaks because edges $(u,v)$ are potentially charged to edges $f \in P_T(u,v)$ far from $S$. We therefore charge each edge $(u,v)\in F$ not only to its matched edge $f$ in $T$, but also to every edge along the path from one of $u,v$ to $f$. Namely, each edge in $T$ has two separate capacities: a \emph{matching capacity} of $1$ and a \emph{walking capacity} of $d=O(\log n)$ (bounding the number of times it can be charged along such paths).

\begin{figure}[H]
    \centering
\begin{tikzpicture}[line cap=round,line join=round]
  \input{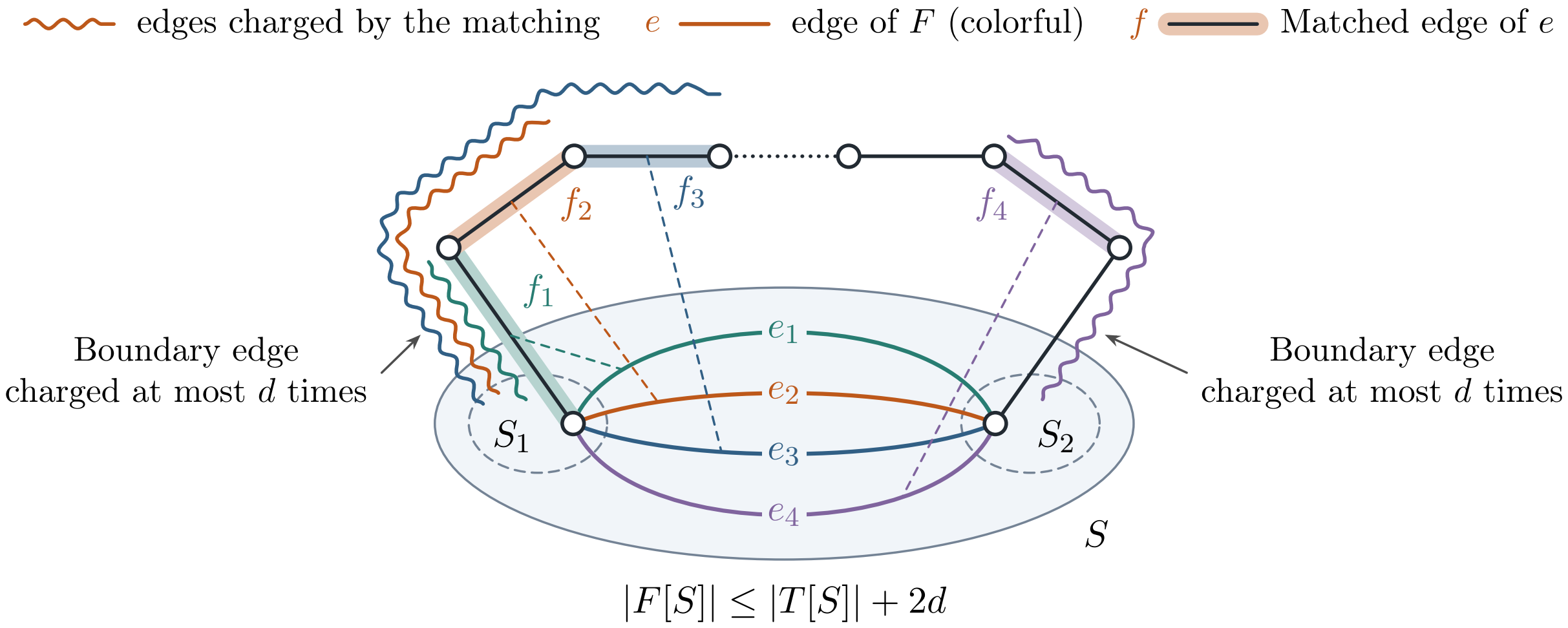}
  \tikzset{boundary/.style={draw=black!70,line width=.65pt,-{Stealth[length=4.5pt]}}}

  \draw[walk,routeink] (-7.77,4.09) -- (-6.86,4.09);
  \node[anchor=west,font=\small] at (-6.76,4.09) {edges charged by the matching};
  \node[anchor=east,font=\small,routeink] at (-1.13,4.09) {$e$};
  \draw[extra,routeink] (-1.06,4.09) -- (-.16,4.09);
  \node[anchor=west,font=\small] at (-.06,4.09) {edge of $F$ (colorful)};
  \node[anchor=east,font=\small,routeink] at (3.87,4.09) {$f$};
  \draw[mark edge,routeink!34] (3.94,4.09) -- (4.84,4.09);
  \draw[tree edge] (3.94,4.09) -- (4.84,4.09);
  \node[anchor=west,font=\small] at (4.94,4.09) {Matched edge of $e$};

  \begin{scope}[scale=1.2]
    \draw[set outline] (0,0) ellipse[x radius=2.98cm,y radius=1.16cm];
    \foreach \i/\side in {1/-1,2/1} {
      \draw[setink,densely dashed,line width=.65pt]
        (2.10*\side,0) ellipse[x radius=.59cm,y radius=.42cm];
      \node at (2.32*\side,-.11) {$S_{\i}$};
    }
    \node at (2.66,-.94) {$S$};

    \foreach \i/\ink/\dx/\h/\pos in {1/treeteal/1.40/.78/.18,2/routeink/.97/.26/.23,
                                3/treeblue/.97/-.26/.37,4/treepurple/1.40/-.78/.72} {
      \draw[extra,\ink] (-1.80,0) .. controls (-\dx,{4*\h/3})
        and (\dx,{4*\h/3}) .. (1.80,0)
        coordinate[pos=\pos] (match\i)
        node[midway,text=\ink,fill=setfill,inner sep=1.5pt] {$e_{\i}$};
    }
    \foreach \side in {-1,1} {
      \coordinate (v\side) at (1.80*\side,0);
      \coordinate (w\side) at (2.86*\side,1.50);
      \coordinate (x\side) at (1.79*\side,2.28);
      \coordinate (y\side) at (.55*\side,2.28);
    }
    \draw[mark edge,treeteal!34] (v-1) -- (w-1);
    \draw[mark edge,routeink!34] (w-1) -- (x-1);
    \draw[mark edge,treeblue!34] (x-1) -- (y-1);
    \draw[mark edge,treepurple!34] (x1) -- (w1);
    \draw[continuation] (y-1) -- (y1);
    \foreach \side in {-1,1} {
      \draw[tree edge] (v\side) -- (w\side) -- (x\side) -- (y\side);
      \foreach \letter in {v,w,x,y}
        \draw[tree dot] (\letter\side) circle[radius=.093cm];
    }
    \node[treeteal] at (-2.09,1.13) {$f_1$};
    \node[routeink] at (-1.77,1.87) {$f_2$};
    \node[treeblue] at (-.81,1.97) {$f_3$};
    \node[treepurple] at (1.77,1.87) {$f_4$};
    \draw[match,treeteal] (-2.33,.75) -- (match1);
    \draw[match,routeink] (-2.325,1.89) -- (match2);
    \draw[match,treeblue] (-1.17,2.28) -- (match3);
    \draw[match,treepurple] (2.325,1.89) -- (match4);

    \draw[walk,treeteal] ([shift={(215.25:.21)},shift={(125.25:.40)}]v-1)
      -- ([shift={(215.25:.21)}]w-1);
    \draw[walk,routeink] ([shift={(215.25:.37)},shift={(125.25:.58)}]v-1)
      -- ([shift={(215.25:.37)}]w-1)
      arc[start angle=215.25,end angle=126.1,radius=.37cm]
      -- ([shift={(126.1:.37)}]x-1);
    \draw[walk,treeblue] ([shift={(215.25:.53)},shift={(125.25:.58)}]v-1)
      -- ([shift={(215.25:.53)}]w-1)
      arc[start angle=215.25,end angle=126.1,radius=.53cm]
      -- ([shift={(126.1:.53)}]x-1)
      arc[start angle=126.1,end angle=90,radius=.53cm]
      -- ([yshift=.53cm]y-1);
    \draw[walk,treepurple] ([shift={(-35.25:.21)},shift={(54.75:.40)}]v1)
      -- ([shift={(-35.25:.21)}]w1)
      arc[start angle=-35.25,end angle=53.9,radius=.21cm]
      -- ([shift={(53.9:.21)}]x1);
  \end{scope}

  \foreach \side/\tip in {-1/3.72,1/3.28} {
    \node[align=center,font=\small] at (6.12*\side,.52)
      {Boundary edge\\charged at most $d$ times};
    \draw[boundary]
      (4.12*\side,.52) -- (\tip*\side,.91);
  }
  \node at (0,-1.84) {$|F[S]|\leq |T[S]|+2d$};
\end{tikzpicture}
    \caption{Adding walking capacities to the edges in $T$ restricts the number of matchings of edges in $F[S]$ to outside of $S$.}
    \label{fig:charging}
\end{figure}

Back to the $b=2$ example, consider an edge $(u,v)\in F[S]$ with $u\in S_1$ and $v\in S_2$ that is matched to an edge $f\notin T[S]$. Its charging path must traverse one of the two boundary edges of the tree path connecting $S_1$ and $S_2$, using one unit of walking capacity. Thus, at most $2d$ edges in $F[S]$ can be matched outside $T[S]$. See \Cref{fig:charging}. This intuition can be extended to $b\geq 3$ by considering the minimal subtree of $T$ connecting all $b$ components of $T[S]$, and we formalize this in \Cref{clm:split-local}.


It remains to show how to implement this charging scheme using a flow network of near-linear size via centroid decomposition, and that this extra walking capacity won't rule out valid edge set $F$.

\paragraph{The Construction.}
With this intuition in mind, we define $\calG(T)$. Inside $\calG(T)$, we have a source vertex $s_e$ for each $e \in E$ and a sink vertex $t_f$ for each edge $f \in T$.

Between vertices $s_e$ and vertices $t_f$, we construct the flow network based on centroid decompositions. We start from $T$ and find a centroid $c$ such that each subtree in $T-c$ has at most $n/2$ vertices. We can then recurse in each subtree and repeatedly find centroids until the tree is empty. We define the whole vertex set $V$ as the first level component, each connected component in $T-c$ as a second level component, and so on. There are $d = O(\log n)$ levels of components in total. 

\begin{figure}[H]
    \centering
\begin{tikzpicture}[font=\small]
  \input{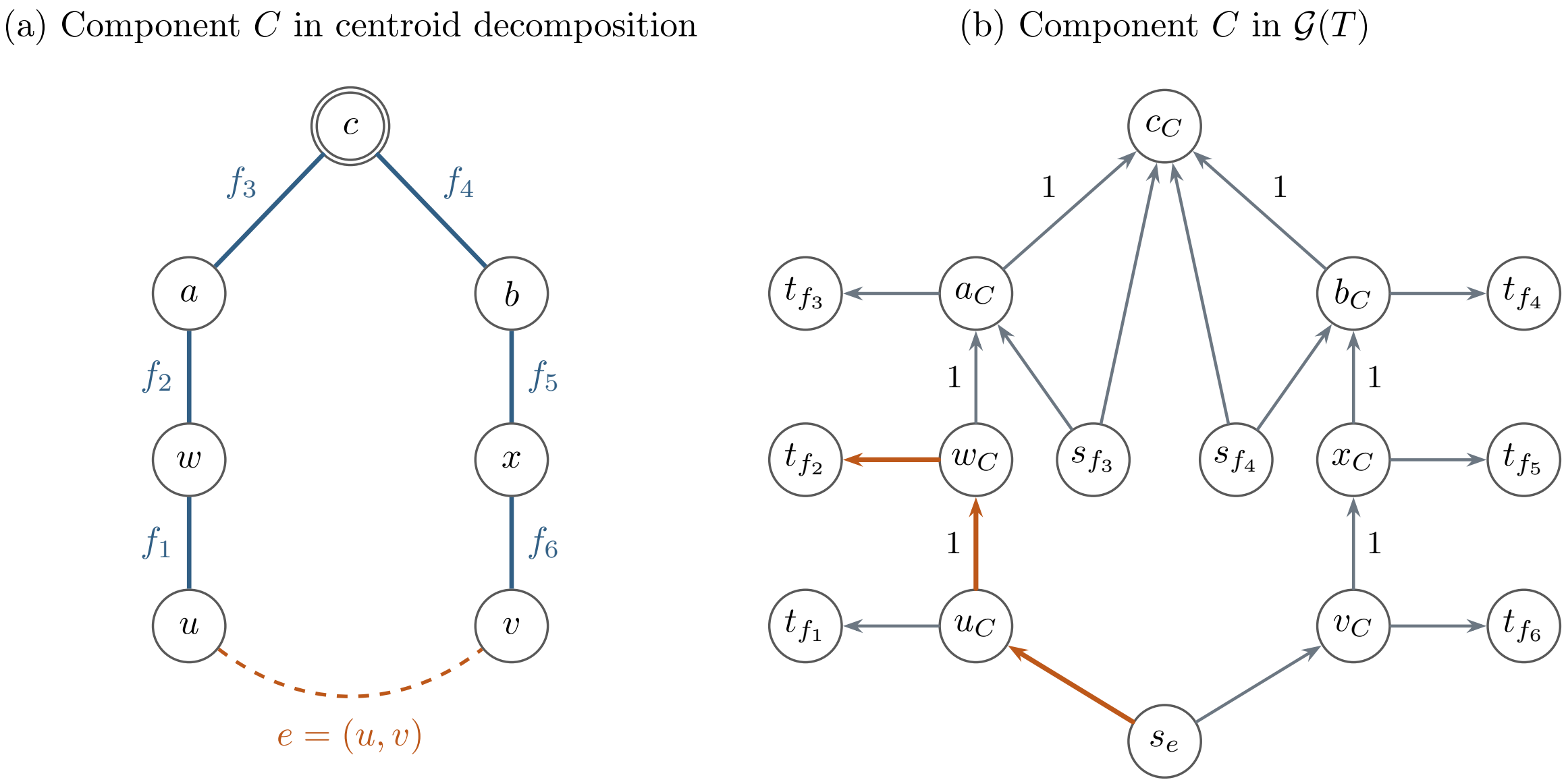}
  \tikzset{
    tree edge/.append style={draw=treeblue,line width=1.25pt},
    unit/.style={inner sep=3.2pt,font=\footnotesize}
  }
  \node[inner xsep=0pt] at (3.46,3.88) {(a) Component $C$ in centroid decomposition};
  \node at (11.44,3.88) {(b) Component $C$ in $\mathcal G(T)$};

  \node[root vertex] (c) at (3.46,2.91) {$c$};
  \foreach \X/\topv/\midv/\botv/\i/\j/\k/\side in {
     1.88/a/w/u/3/2/1/left,
     5.04/b/x/v/4/5/6/right} {
    \foreach \letter/\Y in {\topv/1.27,\midv/-.36,\botv/-1.99} {
      \node[vertex] (\letter) at (\X,\Y) {$\letter$};
    }
    \draw[tree edge] (c) -- node[above \side,inner sep=2.5pt,text=treeblue] {$f_{\i}$} (\topv);
    \draw[tree edge] (\topv) -- node[\side,text=treeblue] {$f_{\j}$} (\midv);
    \draw[tree edge] (\midv) -- node[\side,text=treeblue] {$f_{\k}$} (\botv);
  }
  \draw[draw=routeink,line width=1pt,dashed] (u) to[bend right=38]
    node[below=2pt,text=routeink] {$e=(u,v)$} (v);

  \begin{scope}[xshift=11.44cm,line cap=round,line join=round]
    \node[vertex] (se) at (0,-3.12) {$s_e$};
    \node[vertex] (center) at (0,2.91) {$c_C$};
    \foreach \sign/\side/\first/\second/\third/\i/\j/\k/\arcstyle in {
      -1/left/u/w/a/1/2/3/path arc,
       1/right/v/x/b/6/5/4/arc} {
      \foreach \letter/\Y/\ind/\exitstyle in {
        \first/-1.99/\i/arc,
        \second/-.36/\j/\arcstyle,
        \third/1.27/\k/arc} {
        \node[vertex] (\letter C) at ({1.85*\sign},\Y) {$\letter_C$};
        \node[vertex] (sink) at ({3.52*\sign},\Y) {$t_{f_{\ind}}$};
        \draw[\exitstyle] (\letter C) -- (sink);
      }
      \draw[\arcstyle] (se) -- (\first C);
      \draw[\arcstyle] (\first C) -- node[unit,\side] {$1$} (\second C);
      \draw[arc] (\second C) -- node[unit,\side] {$1$} (\third C);
      \draw[arc] (\third C) -- node[unit,above \side] {$1$} (center);
      \node[vertex] (source) at ({.70*\sign},-.36) {$s_{f_{\k}}$};
      \draw[arc] (source) -- (\third C);
      \draw[arc] (source) -- (center);
    }
  \end{scope}
\end{tikzpicture}
    \caption{One component $C$ of the centroid decomposition of $T$, as well as its corresponding part of $\calG(T)$. In~\thefigure(b) unlabeled arcs have infinite capacity. The orange path matches $e = (u,v)$ to $f_2 = (w,a)$.}
    \label{fig:centroid-network}
\end{figure}

For each component $C$ and every vertex $v \in C$, we add a vertex $v_C$ corresponding to $v$. We link the following edges related to vertices in $C$:

\begin{itemize}
    \item For each edge $e = (u,v) \in E$, if $C$ is the unique minimal component containing both $u$ and $v$, we assign $e$ to $C$ and link $s_e \rightarrow u_C, s_e \rightarrow v_C$ with capacity $\infty$.
    \item Let $c$ be the centroid of the subtree $T[C]$, and root $T[C]$ at $c$. Then for each non-root vertex $v \in C$ with parent $p$, we link $v_C \rightarrow p_C$ with capacity $1$, allowing one unit of walking capacity on this edge per level.
    \item For $f = (v,p)$, we link $v_C \rightarrow t_f$ with capacity $\infty$.
\end{itemize}
See \Cref{fig:centroid-network} for an illustration of the network.

We explain the flow network in the following claims. Given any set $F \subseteq E$ with $|F|=n-1$, we define the demand as follows:

\begin{itemize}
    \item For every edge $e \in F$, we set $\mathbf{d}(s_e) = -1$.
    \item For every edge $f \in T$, we set $\mathbf{d}(t_f) = 1$, enforcing a unit matching capacity for $f$.
\end{itemize}

We say an edge set $F$ is \emph{routable} if the above demand is routable. Given any integral flow that routes such an edge set, we decompose it into paths such that each path has the form $s_e \leadsto t_f $ with $e \in F$ and $f \in T$. Hereby we say $e$ is \emph{matched} to $f$ in the flow.

We begin by characterizing when there is a path from $s_e \leadsto t_f$ in $\calG(T)$.

\begin{claim}
    \label{clm:fund-cycle}
    For $e=(u,v) \in E$ and $f \in T$, the directed network $\calG(T)$ has a path $s_e \leadsto t_f$ if and only if $f \in P_T(u,v)$.
\end{claim}

\begin{proof}
    Suppose $C$ is the unique minimal component containing $e$. Then the centroid $c$ of $T[C]$ must be on the $u,v$ path in $T$. Suppose a path $s_e \leadsto t_f$ exists; we trace the path. When it is currently at some vertex $x_C$ for some $x \in C$, it either goes to $p_C$ where $p$ is the parent of $x$ in $T[C]$, or exits at $t_f$ where $f = (x,p)$.
    
    Therefore, a $s_e \leadsto t_f$ path starts at either $u_C$ or $v_C$ and then follows the tree path between $u$ and $c$ or $v$ and $c$, and finally stops on some edge $f$ on the tree path. Thus, $f$ is on the union of the $u \leadsto c$ and $v \leadsto c$ tree paths, which is exactly the tree path between $u$ and $v$ (using that $c$ lies on the tree path between $u$ and $v$). The converse follows from the fact that the path we traced is valid for any $f \in P_T(u,v)$.
\end{proof}

Therefore, if we dismiss the capacity constraint on $u_C \rightarrow p_C$, then the network just matches every edge $e \in E$ with every edge $f \in T$ in its fundamental cycle. The added capacity constraint on $u_C \rightarrow p_C$ is used to make sure that most matches between $e \in E$ and $f \in T$ are \emph{local}:

\begin{claim}
    \label{clm:split-local}
    Suppose an integral flow in the network $\calG(T)$ routes an edge subset $F$. Let $S \subseteq V$ such that $T[S]$ has $b$ connected components. Then there are at most $2(b-1)d$ edges $e \in F \cap G[S]$ matched to edges $f \notin T[S]$.
\end{claim}

\begin{proof}
    We first note that, when $e=(u,v)$ connects two endpoints in the same subtree, then $e$ must be matched to some edge $f$ inside the subtree by \Cref{clm:fund-cycle}. Otherwise, let $C$ be the unique minimal component containing $e$; we note that to match $s_e$ and $t_f$, the path must pass through all $(w_C, p_C)$ edges for $(w,p)\ne f$ on the unique tree path from $u$ to $f$ (when $f$ is on the path from $u$ to the centroid) or all such edges on the unique tree path from $v$ to $f$ (when $f$ is on the path from $v$ to the centroid).
    
    Now we let $T' \subseteq T$ be the unique smallest subtree connecting all $b$ disjoint subtrees in $T[S]$. There are at most $2(b-1)$ boundary edges $(w,p)$ that link $S$ to $V-S$ in $T'$ (since we use at most $b-1$ paths to link all components). Consider cutting the $(w_C, p_C)$ flow network edges for all such $(w,p)$ and all levels of components $C$ where $p$ is the parent of $w$. Then, if $e$ is matched to any non-boundary edge $f$ that is outside $S$, the flow path in the network must pass some $(w_C, p_C)$ edge for the first boundary edge $(w,p)$ that the tree path from $u$ to $f$ or from $v$ to $f$ passes.

    Thus, cutting all such edges $(w_C, p_C)$ will block all such paths matching $s_e$ and $t_f$, for \emph{any} $e$ between components in $T[S]$. Since we cut at most $2(b-1)(d-1)$ total edges (the last level consists only of singletons) and the paths matching any such pair must be edge disjoint, the claim follows after adding at most $2(b-1)$ matches to boundary edges.
\end{proof}

\Cref{clm:split-local} is enough to prove that the flow network $\calG(T)$ suitably captures our Nash-Williams intuition for property \Cref{lem:split-subroutine}\ref{cond:ell}, as we formalize in the next lemma.
\begin{lemma}
    \label{lem:routable-ltrees}
    Define $\ell:=2d$. If an edge set $F$ with $|F|=n-1$ is routable, then $(\ell-1)T+F$ decomposes into $\ell$ spanning trees.
\end{lemma}

\begin{proof}
    It suffices to show that $((\ell-1)T+F)[S]$ has at most $\ell(|S|-1)$ edges for any non-empty $S \subseteq V$. Suppose $T[S]$ contains $b$ connected subtrees; then $T[S]$ has exactly $|S|-b$ edges.
    
    We bound the number of edges in $F[S]$. Among all edges $e\in F[S]$, there are at most $|S|-b$ edges matched to edges $f \in T[S]$, and by \Cref{clm:split-local}, there are at most $2(b-1)d$ edges matched to edges $f \notin T[S]$. Therefore, the total number of edges in $((\ell-1)T+F)[S]$ is at most $(\ell-1)(|S|-b) + (|S|-b+2(b-1)d) = \ell(|S|-b) + \ell(b-1) = \ell(|S|-1)$. Therefore, the statement holds.
\end{proof}

Finally, we show that any spanning tree is itself routable in the flow network.
\begin{lemma}
    \label{lem:tree-routable}
    If $F$ is a spanning tree, then $F$ is routable in the flow network.
\end{lemma}

\begin{figure}[H]
        \centering
\begin{tikzpicture}[font=\small,line cap=round,line join=round]
  \input{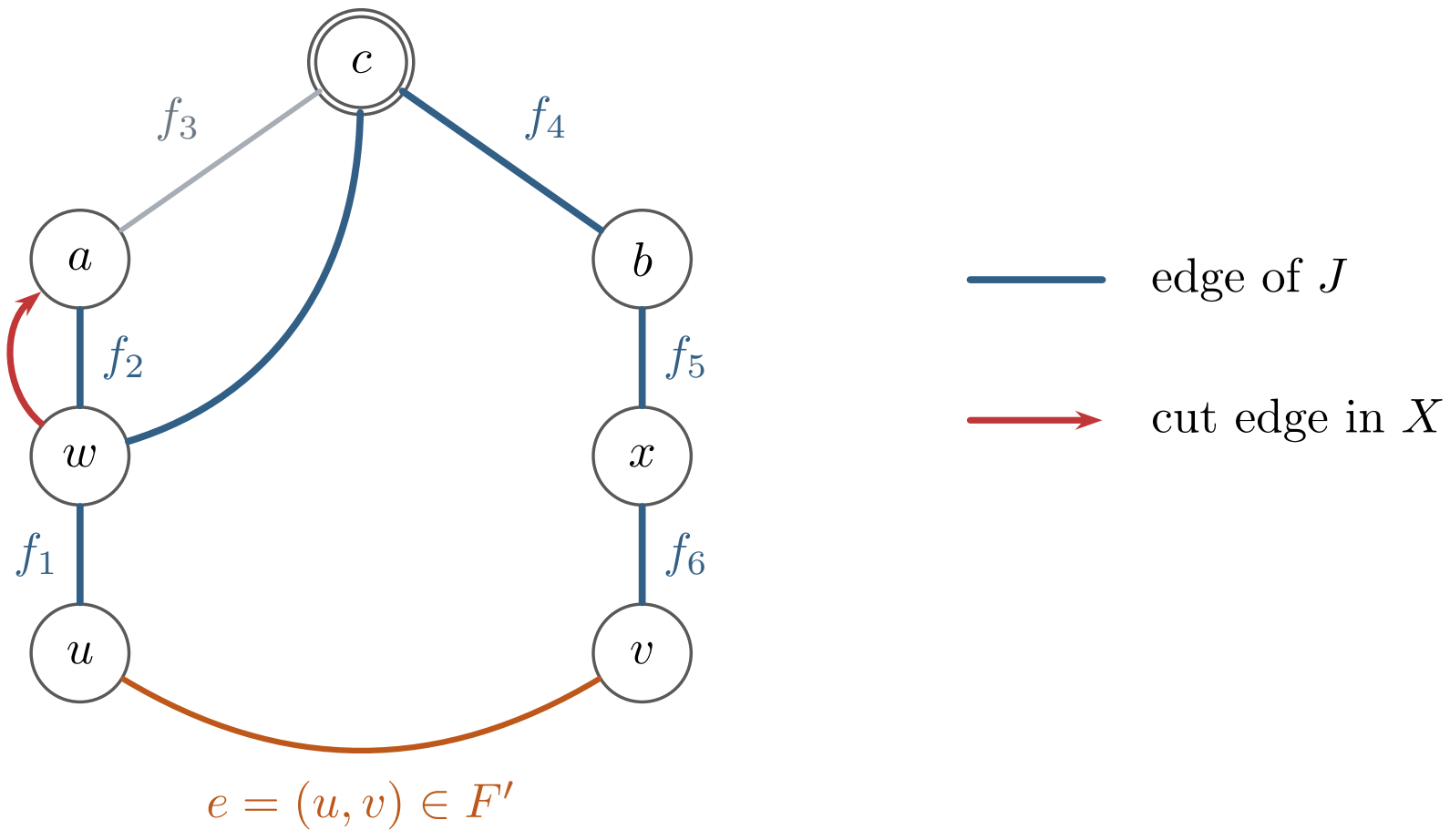}
  \tikzset{J edge/.style={draw=treeblue,line width=1.45pt}}

  \node[root vertex] (c) at (0,2.55) {$c$};
  \node[vertex] (a) at (-2.04,1.12) {$a$};
  \node[vertex] (w) at (-2.04,-.31) {$w$};
  \node[vertex] (u) at (-2.04,-1.74) {$u$};
  \node[vertex] (b) at (2.04,1.12) {$b$};
  \node[vertex] (x) at (2.04,-.31) {$x$};
  \node[vertex] (v) at (2.04,-1.74) {$v$};
  \draw[extra,routeink] (u) to[bend right=31]
    node[below=2pt] {$e=(u,v)\in F'$} (v);
  \draw[tree edge,draw=edgegray!60] (a) -- node[above left,text=edgegray] {$f_3$} (c);

  \draw[J edge] (u) -- node[left,text=treeblue] {$f_1$} (w)
    -- node[right,text=treeblue] {$f_2$} (a);
  \draw[cut arc] (w) to[bend left=50] (a);
  \draw[J edge] (w) to[out=17,in=-91] (c);
  \draw[J edge] (c) -- node[above right,text=treeblue] {$f_4$} (b)
    -- node[right,text=treeblue] {$f_5$} (x)
    -- node[right,text=treeblue] {$f_6$} (v);

  \draw[J edge] (4.42,.97) -- (5.38,.97);
  \node[anchor=west] at (5.60,.97) {edge of $J$};
  \draw[cut arc] (4.42,-.05) -- (5.38,-.05);
  \node[anchor=west] at (5.60,-.05) {cut edge in $X$};
\end{tikzpicture}
        \caption{Tracing the tree path corresponding to $e = (u,v) \in F'$. The red cut arc $(w_C,a_C) \in X$ induces the shortcut edge $(w,c)$ in $J$ (blue). The edge $f_2 = (w,a)$ also belongs to $J$ since $w_C$ can reach $t_{f_2}$ directly.}
        \label{fig:auxiliary-graph}
    \end{figure}

\begin{proof}
    Assume for the sake of contradiction that $F$ is not routable. By the max-flow min-cut theorem (connecting a super-source to $\{s_e : e \in F\}$ and $\{t_f : f \in T\}$ to a super-sink with unit-capacity edges), there exists a cut with subsets $F' \subseteq F$ and $T - T' \subseteq T$ on the source side and $F - F'$ and $T'$  on the sink side such that $F'$ cannot reach $T'$ without crossing the cut and the cut has total capacity less than $n - 1$. Letting $X$ be the set of unit-capacity edges $(w_C, p_C)$ crossing the cut, this gives $|F - F'| + |T- T'| + |X| < n-1$; $|F - F'| + |T- T'| + |X|$ is exactly the capacity of the cut. Since $|F| = n-1$, this is equivalent to $|T - T'| + |X| < |F'|$. The cut is shown in \Cref{fig:routability-cut}.
    %
    \begin{figure}[H]
        \centering
\begin{tikzpicture}[font=\small,line cap=round,line join=round]
  \input{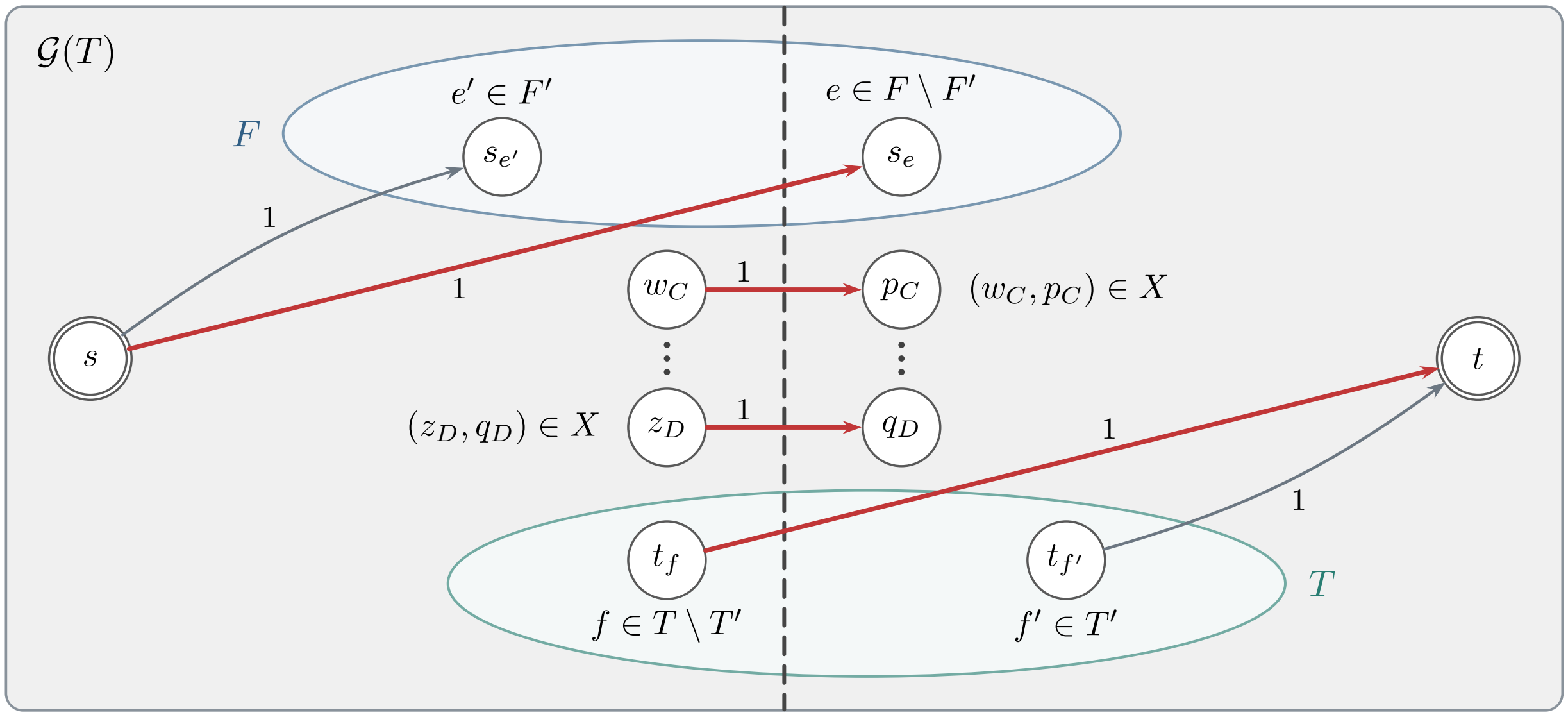}
  \tikzset{
    vertex/.append style={minimum size=8mm},
    group/.style={draw=#1!65,fill=#1!5,line width=.75pt},
    unit/.style={inner sep=1.7pt,font=\footnotesize}
  }

  \draw[draw=edgegray!80,fill=black!6,line width=.7pt,rounded corners=5pt]
    (-8.03,-3.63) rectangle (8.03,3.63);
  \node[font=\normalsize,anchor=north west] at (-7.85,3.47) {$\mathcal G(T)$};

  \path[group=treeblue] (-.85,2.32) ellipse[x radius=4.32cm,y radius=.96cm];
  \path[group=treeteal] (.85,-2.32) ellipse[x radius=4.32cm,y radius=.96cm];
  \node[font=\normalsize,text=treeblue] at (-5.55,2.32) {$F$};
  \node[font=\normalsize,text=treeteal] at (5.55,-2.32) {$T$};

  \draw[draw=black!73,dash pattern=on 5pt off 3.4pt,line width=1.12pt]
    (0,3.62) -- (0,-3.62);

  \node[root vertex] (s) at (-7.16,0) {$s$};
  \node[vertex] (sourcein) at (-2.91,2.08) {$s_{e'}$};
  \node[vertex] (sourceout) at (1.21,2.08) {$s_e$};
  \node at (-2.91,2.755) {$e'\in F'$};
  \node at (1.21,2.755) {$e\in F\setminus F'$};
  \draw[arc] (s) to[bend left=10] node[unit,above left] {$1$} (sourcein);
  \draw[cut arc] (s) -- node[unit,below=1pt,pos=.45] {$1$} (sourceout);

  \foreach \Y/\child/\parent in {.71/w_C/p_C,-.71/z_D/q_D} {
    \node[vertex] (tail) at (-1.21,\Y) {$\child$};
    \node[vertex] (head) at (1.21,\Y) {$\parent$};
    \draw[cut arc] (tail) -- node[unit,above,pos=.24] {$1$} (head);
  }
  \foreach \X in {-1.21,1.21}
    \foreach \Y in {-.14,0,.14}
      \fill[black!75] (\X,\Y) circle[radius=.92pt];
  \node[anchor=west] at (1.76,.71) {$(w_C,p_C)\in X$};
  \node[anchor=east] at (-1.76,-.71) {$(z_D,q_D)\in X$};

  \node[vertex] (sinkin) at (-1.21,-2.08) {$t_f$};
  \node[vertex] (sinkout) at (2.91,-2.08) {$t_{f'}$};
  \node at (-1.21,-2.755) {$f\in T\setminus T'$};
  \node at (2.91,-2.755) {$f'\in T'$};
  \node[root vertex] (t) at (7.16,0) {$t$};
  \draw[cut arc] (sinkin) -- node[unit,above=1pt,pos=.55] {$1$} (t);
  \draw[arc] (sinkout) to[bend right=10] node[unit,below right] {$1$} (t);
\end{tikzpicture}
        \caption{The cut from the max-flow min-cut theorem. The $|F - F'| + |T - T'| + |X|$ many cut-edges are shown in red.}
        \label{fig:routability-cut}
    \end{figure}

    We seek to contradict this cut inequality. To this end, consider an (undirected) auxiliary graph $J$ on the same vertex set as $H$, with edge set defined as follows:
    \begin{itemize}
        \item For any edge $f \in T - T'$, add $f$ to $J$.
        \item For any edge $(w_C,p_C) \in X$ with $c$ the centroid of component $C$, link $w$ and $c$ in $J$.
    \end{itemize}
    Importantly, by definition $J$ has exactly $|T - T'| + |X|$ edges, so we reach a contradiction if we can show $J$ must have at least $|F'|$ total edges. Let $b$ be the number of connected components in $J$, so that $|T-T'| + |X| \geq n - b$; we show that $n - b \geq |F'|$. Since $F' \subseteq F$ is a forest, it suffices to show that, for each $(u,v) \in F'$, $u$ and $v$ belong to the same connected component of $J$. Indeed, then each connected component $K$ of $J$ must have at most $|K| - 1$ edges in $F'$, and so $|F'| \leq n - b$.

     Fix an edge $e=(u,v) \in F'$ assigned to component $C$, and let $c$ be the centroid of $T[C]$. We trace the $u \leadsto c$ path in $T$. Starting from $w=u$ (so $w_C$ is on the source side), while $w \neq c$ there are two cases:
    \begin{itemize}
        \item $(w_C,p_C) \in X$; in this case, $w$ is linked to $c$ in $J$.
        \item Otherwise, $(w_C,p_C)$ is not cut, so $p_C$ is also on the source side. For $f=(w,p)$ (where $p$ is the parent of $w$ in the tree when rooted at $c$), $f \in T-T'$ (since $(w_C,t_f)$ cannot be cut) and $w$ is linked to $p$ in $J$.
    \end{itemize}
    In the second case, as long as $p \neq c$, we continue, tracing the $(w_C,p_C)$ edge in the flow network, setting $w=p$, and repeating the case analysis. Eventually, we either have $p = c$ or the first case. Either way, this shows that $u$ is connected to $c$ in $J$. By the same argument, $v$ is connected to $c$ in $J$. Hence, for every edge $e = (u,v) \in F'$, $u$ and $v$ are connected in the auxiliary graph $J$. See \Cref{fig:auxiliary-graph} for an example. As described above, this suffices to contradict the cut inequality $|T- T'| + |X| < |F'|$; $F$ is routable.
    \end{proof}





\subsection{The Full Flow Network}

Given both guide trees $T_1,T_2$, we now construct a combined flow network $\calG$ for them based on $\calG(T_1)$ and $\calG(T_2)$. First, we scale up capacities in both graphs by $k_1$ and $k_2$, respectively. Then we combine the disjoint union of these two graphs. On the source side, we introduce a new vertex $v_e$ for every edge $e \in H$. We link from $v_e$ to two original $s_e$ copies (denoted by $s_{e1},s_{e2}$) in $\calG(T_1)$ and $\calG(T_2)$ with capacity infinity. We further add a super source $s$ and add edges $s \to v_e$ with capacity $1$ for every edge $e \in H$.


Observe that any flow in $\calG(T_1)$ (or $\calG(T_2)$) routing an edge set $F$ can be projected to $\calG$ in the following way:

\begin{itemize}
    \item For any edge from $\calG(T_1)$ (or $\calG(T_2)$), put the same flow amount back into its copy in the whole graph $\calG$.
    \item For any edge $e \in F$, put flow $1$ on the edges $s \to v_e \to s_{e1}$ (or $s_{e2}$).
\end{itemize}

We also give costs to the edges in the network. For each edge $v_e \to s_{e1}$, its cost is $\bc(e_1)$; for each edge $v_e \to s_{e2}$, its cost is $\bc(e_2)$. All other edges have cost $0$. 

Using the fact that $H$ contains $k$ edge-disjoint spanning trees and our discussion of the flow network $\calG(T)$, we deduce the following lemma.

\begin{lemma}
    \label{lem:split-full}
    Consider the demand $\bd$ in $\calG$ with  $-k(n-1)$ demand on the super source and $k_1, k_2$ on each sink $t_f$ in $\calG(T_1), \calG(T_2)$, respectively. This demand is routable. Moreover, the min-cost flow routing the demand has cost at most $\OPT$.
\end{lemma}

\begin{proof}
    We consider the min-cost packing $(H_1^*,H_2^*)$ in $H$. We further decompose the edge sets of $H_1^*,H_2^*$ into $k_1$ and $k_2$ trees. Using Lemma~\ref{lem:tree-routable}, we can route each such tree in $H_1^*$ inside $\calG(T_1)$, and route each such tree in $H_2^*$ in $\calG(T_1)$. 
    
    Project the flows in all graphs into the combined graph $\calG$. We note that, when we add all of the projected flows, the edge constraints in $\calG$ are still satisfied. On edges $s \to v_e$, we project at most once in the tree since $e$ appears at most once in a tree in a packing of $H_1^*$ or $H_2^*$.  The other finite capacity edges have their capacity constraints scaled up by $k_1$ or $k_2$, so the union will not exceed the constraint. Also, the flow has cost exactly $\OPT$, since we pay $\bc(e_1)$ for $e \in H_1$ in the flow, and $\bc(e_2)$ for $e \in H_2$ in the flow, when projected on the edge $v_e \to s_{e1}$ or $v_e \to s_{e2}$. Therefore, there exists a flow of cost $\OPT$ routing the full demand, as required.
\end{proof}
\begin{figure}[H]
    \centering
    \begin{tikzpicture}[font=\small,line cap=round,line join=round]
  \input{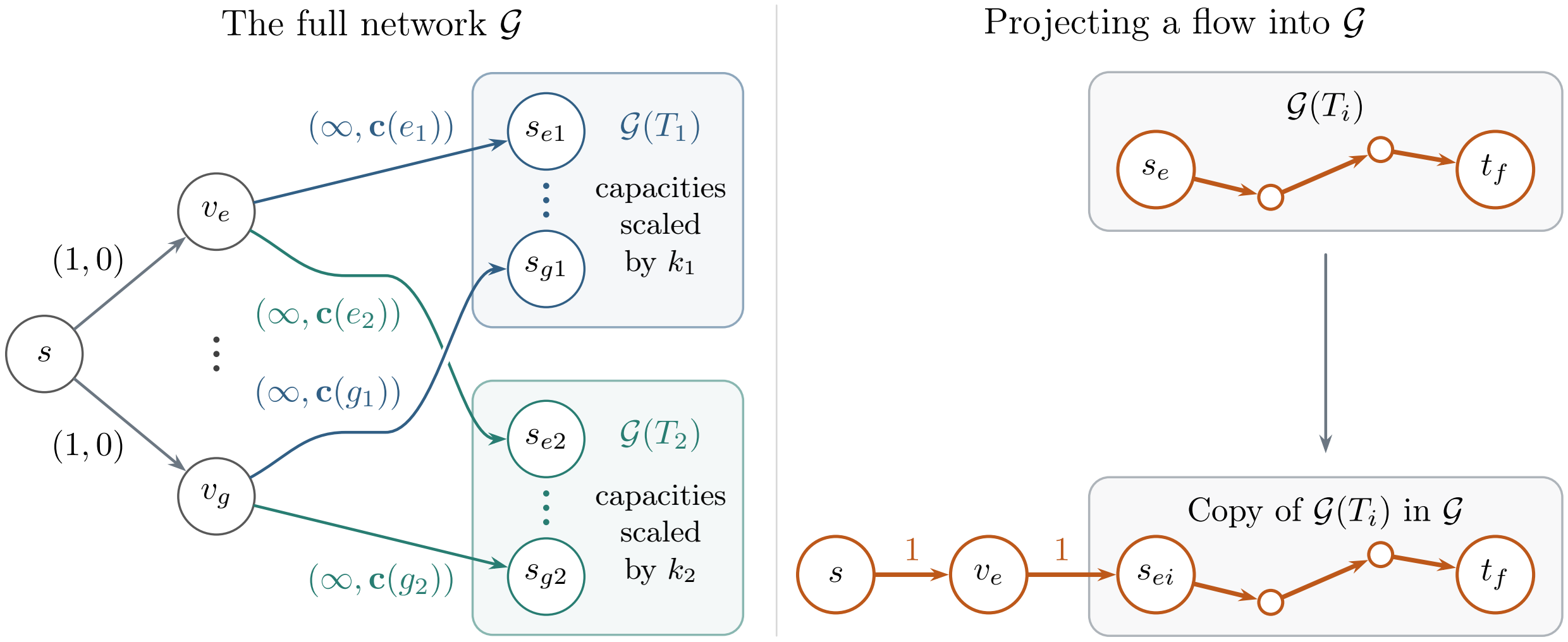}
  \tikzset{
    vertex/.append style={minimum size=8mm},
    region/.style={draw=#1!55,fill=#1!5,rounded corners=6pt,line width=.65pt},
    path vertex/.style={vertex,draw=routeink,line width=.95pt},
    inner vertex/.style={path vertex,minimum size=2.5mm}
  }

  \node[font=\normalsize] at (3.6,3.45) {The full network $\mathcal G$};
  \node[font=\normalsize] at (12,3.45) {Projecting a flow into $\mathcal G$};
  \draw[black!15,line width=.5pt] (7.83,-2.95) -- (7.83,3.65);

  \node[vertex] (s) at (.17,0) {$s$};
  \node[vertex] (ve) at (1.97,1.49) {$v_e$};
  \node[vertex] (vg) at (1.97,-1.49) {$v_g$};
  \foreach \y in {-.15,0,.15}
    \fill[black!75] (1.97,\y) circle[radius=.92pt];
  \draw[arc] (s) -- node[above left,inner sep=1pt] {$(1,0)$} (ve);
  \draw[arc] (s) -- node[below left,inner sep=1pt] {$(1,0)$} (vg);

  \foreach \i/\sign/\ink in {1/1/treeblue,2/-1/treeteal} {
    \begin{scope}[yshift={1.61*\sign cm}]
      \path[region=\ink] (4.65,-1.33) rectangle (7.48,1.33);
      \node[vertex,draw=\ink] (se\i) at (5.42,.72) {$s_{e\i}$};
      \node[vertex,draw=\ink] (sg\i) at (5.42,-.72) {$s_{g\i}$};
      \foreach \y in {-.15,0,.15}
        \fill[\ink] (5.42,\y) circle[radius=.92pt];
      \node[text=\ink] at (6.62,.76) {$\mathcal G(T_{\i})$};
      \node[align=center,font=\footnotesize] at (6.62,-.28)
          {capacities\\scaled\\by $k_{\i}$};
    \end{scope}
  }
  \draw[arc,treeblue] (ve) -- node[above=4pt] {$(\infty,\mathbf c(e_1))$} (se1);
  \draw[arc,treeteal] (vg) -- node[below=4pt] {$(\infty,\mathbf c(g_2))$} (sg2);
  \draw[arc,treeteal] (ve) to[out=-29,in=180] (3.32,.82)
    -- (3.74,.82) .. controls (4.27,.82) and (4.52,-.89) .. (se2.west);
  \begin{scope}
    \clip (4,-.32) rectangle (4.62,.32);
    \draw[white,line width=3.4pt] (3.74,-.82)
      .. controls (4.27,-.82) and (4.52,.89) .. (sg1.west);
  \end{scope}
  \draw[arc,treeblue] (vg) to[out=29,in=180] (3.32,-.82)
    -- (3.74,-.82) .. controls (4.27,-.82) and (4.52,.89) .. (sg1.west);
  \node[treeteal] at (3.14,.41) {$(\infty,\mathbf c(e_2))$};
  \node[treeblue] at (3.14,-.41) {$(\infty,\mathbf c(g_1))$};

  \foreach \name/\y/\source/\title in {
      old/2.12/e/{$\mathcal G(T_i)$},
      new/-2.12/ei/{Copy of $\mathcal G(T_i)$ in $\mathcal G$}} {
    \begin{scope}[yshift=\y cm]
      \path[region=edgegray] (11.1,-.83) rectangle (16.05,.83);
      \node at (13.575,.46) {\title};
      \node[path vertex] (\name-in) at (11.8,-.19) {$s_{\source}$};
      \node[inner vertex] (\name-u) at (13,-.48) {};
      \node[inner vertex] (\name-v) at (14.15,.02) {};
      \node[path vertex] (\name-out) at (15.35,-.19) {$t_f$};
      \draw[path arc] (\name-in) -- (\name-u);
      \draw[path arc] (\name-u) -- (\name-v);
      \draw[path arc] (\name-v) -- (\name-out);
    \end{scope}
  }
  \draw[arc] (13.575,1.04) -- (13.575,-1.04);
  \node[path vertex] (sup) at (8.45,-2.31) {$s$};
  \node[path vertex] (choice) at (10.05,-2.31) {$v_e$};
  \draw[path arc] (sup) -- node[above,text=routeink] {$1$} (choice);
  \draw[path arc] (choice) -- node[pos=.38,above,text=routeink] {$1$} (new-in);
\end{tikzpicture}
    \captionsetup{justification=centering}
    \caption{The full flow network $\calG$ and the projection of a flow path in $\calG(T_i)$ into $\calG$.}
    \label{fig:full-flow-network}
\end{figure}
\subsection{Concluding the Proof of \Cref{lem:split-subroutine}} \label{sec:proof-of-split-sub}
We complete this section with the proof of \Cref{lem:split-subroutine}, our key flow subroutine lemma. The lemma is restated below.
\splitsub*
\begin{proof}
   First we check that the size of $\calG$ is $\widetilde{O}(m)$, so we can afford to compute a min-cost flow on it. Note that $\calG$ has $O(m)$ extra edges beyond those in the induced copies of $\calG(T_i)$. Moreover, each node in $\calG(T_i)$ has out-degree $O(1)$ by definition, and there are $O(m + nd)$ total vertices. 
   
   Now that we know we can afford to, compute a min-cost (integral) flow routing the demand $\bd$ from \Cref{lem:split-full} in $\calG$.  Since each edge $(s,v_e)$ has capacity $1$, we know at most one edge among $(v_e,s_{e1})$ and $(v_e,s_{e2})$ carries flow. Define vector $\bh$ so that $\bh(e_i)=1$ if $(v_e,s_{ei})$ carries flow and zero otherwise. Define $\bh_i(e) = \bh(e_i)/k_i$ for $i=1,2$ taking values $0$ or $1/k_i$. From the above discussion, $\sum_{i=1}^2 \bh(e_i) \leq 1$ for each $e \in E$ and hence $k_1 \bh_1 + k_2 \bh_2 \leq \bone$. Moreover, the cost of the flow $\bh$  is then $\bc \cdot \bh \leq \OPT$ by \Cref{lem:split-full}.  Therefore we get $\bh_i(e) \in \{0, 1/k_i\}$ for each $e \in H$ and $i \in \{1,2\}$ from \ref{cond:split-a}, \ref{cond:split-partition}, and $\sum_{i=1}^2 k_i \bc_i \cdot \bh_i \leq \OPT$ in \ref{cond:split-cost}.

    Next, we check that $\bh_i(E) = n -1$ for each $i$, as needed for \ref{cond:split-b}. Consider the flow in the full network $\calG$. By restricting it to the induced copies of $\calG(T_1)$ and $\calG(T_2)$, we have two flows, routing from $\{s_{ei}:\bh(e_i) = 1\}$ to $\{t_f: f \in T_i\}$. Each flow routes the demand $\bd_i(s_{ei})=-\bh(e_i)$ and $\bd_i(t_f) = k_i$. Then, by scaling each flow by $1/k_i$, we get two fractional flows routing demands $\bd_i'(s_{ei})=-\bh(e_i)/k_i = -\bh_i(e)$ and $\bd_i'(t_f) = 1$. By flow conservation, $\bh_i(E) = \bd_i'(T_i) = n-1$.

    The remaining properties depend on the rounded integral flows $\Bf_i$. We define those next. In each graph $\calG(T_i)$, add a virtual source $s_i$ that links to all $s_{ei}$ and put flow $\bh_i(e)$ on each edge $(s,s_{ei})$. Combined with the induced flow on $\calG(T_i)$, each flow routes the demand $\bb_i$ with $\bb_i(s) = -\bh_i(E) = -(n-1)$ and $\bb_i(t_f) = 1$. Apply the flow rounding algorithm in \Cref{thm:flow-rounding} to obtain an integral flow for the same demand. Let $\mathbf{f}_i$ be an indicator vector that $\mathbf{f}_i(s_{ei})=1$ if $(s,s_{ei})$ carries flow, and otherwise $0$, and we note that $\mathbf{0} \leq \mathbf{f}_i \leq \mathbf{1}$ and $\EE[\mathbf{f}_i]=\bh_i$ by \Cref{thm:flow-rounding}. Therefore, \ref{cond:split-a} and \ref{cond:split-b} hold, with \ref{cond:split-b} using that $\Bf_i$ still routes the demand $\bb_i$, and by linearity of expectation \ref{cond:split-cost} also holds.

    It remains to prove \ref{cond:ell}. For this, note that, by deleting all edges incident to the virtual source $s_i$, the above flow $\Bf_i$ routes a demand $\bb'$ defined by $\bb'(s_{ei}) = -\mathbf{f}_i(e_i)$ and still $\bb'(t_f) = 1$. That is, for $F_i$ the edge set in \ref{cond:ell}, we know $F_i$ is routable as in \Cref{lem:routable-ltrees}. Therefore, \ref{cond:ell} follows from \Cref{lem:routable-ltrees}.
\end{proof}

\section{Tree Exchange}
\label{sec:tree-exchange}
For the last step in proving \Cref{thm:main-result}, we are given a \emph{complete $k$-intersection} $H$ as a directed subgraph with its partition into trees $T_1,\ldots,T_k$. The goal is to convert $T_1,\ldots,T_k$ into arborescences $A_1,\dots,A_k$, while still using arcs in $H$.

\treeexchange*

Our strategy is as follows. Suppose a vertex $v$ has in-degree $1$ and out-degree at most $1$ in each $T_i$. Then, by simultaneously shortcutting $v$ in every $T_i$, eliminating $v$ results in a valid complete $k$-intersection on the vertex set after deleting $v$. Thus our algorithm can be performed recursively. Below, we first explain how to \emph{normalize} a vertex $v$ to satisfy the above degree condition, and then we describe the whole algorithm.

\subsection{Normalizing a Vertex}

Since $H$ has $k(n-1)$ edges in total, by averaging there exists a vertex $v \neq r$ in $H$ with out-degree $d^+_H(v)\leq k$. The following lemma shows that, by repeatedly performing symmetric tree exchanges \'{a} la Lemma~\ref{lem:exchange}, one can \emph{normalize}  $v$ so that it has in-degree $1$ and out-degree at most $1$ in each $T_i$.

\begin{lemma}[Normalization]\label{lem:normalization}
Let $v \neq r$ be a vertex in $H$ with out-degree $d^+_H(v)\leq k$. With at most $2(k-1)$ symmetric exchanges between trees, the partition of $H$ can be changed so that every tree $T_i$ contains exactly one incoming arc of $v$ and at most one outgoing arc of $v$.
\end{lemma}

\begin{figure}[H]
    \centering
\begin{tikzpicture}[font=\small,line cap=round,line join=round]
  \input{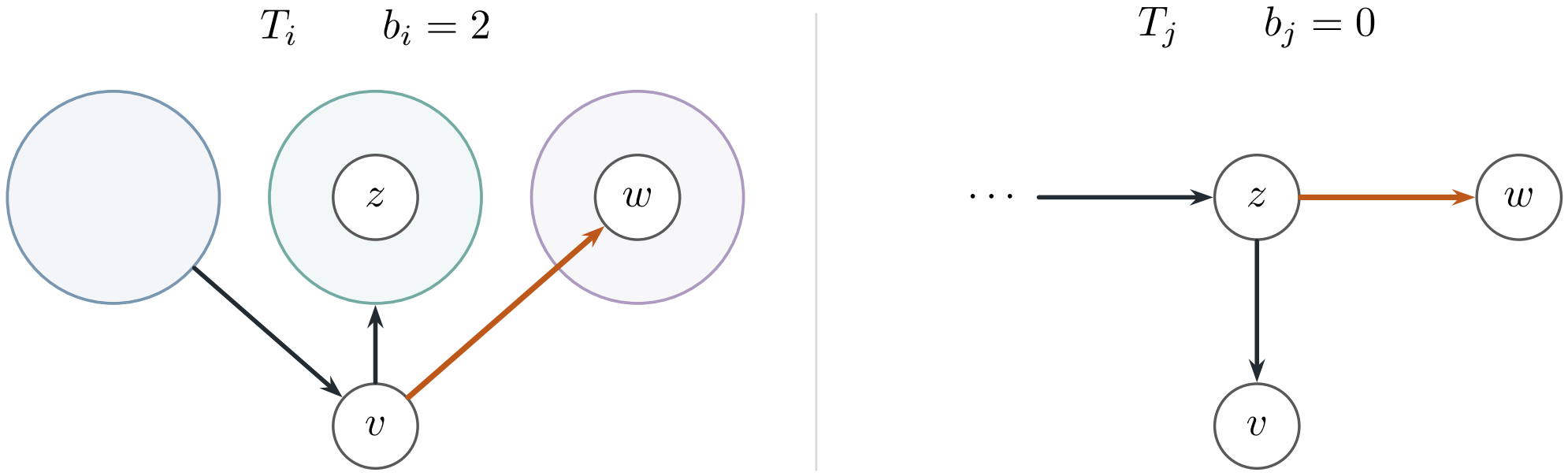}
  \foreach \offset/\idx/\degree in {-3.70/i/2,3.70/j/0} {
    \begin{scope}[xshift=\offset cm]
      \node at (0,1.43) {$T_{\idx}\qquad b_{\idx}=\degree$};
      \ifnum\degree=2
        \node[component=treeblue,circle,minimum size=1.78cm] (rest) at (-2.20,0) {};
        \node[component=treeteal,circle,minimum size=1.78cm] (zcomponent) at (0,0) {};
        \path[component=treepurple] (2.20,0) circle[radius=.89cm];
      \else
        \node (rest) at (-2.20,0) {$\cdots$};
      \fi
      \node[vertex] (z) at (0,0) {$z$};
      \node[vertex] (w) at (2.20,0) {$w$};
      \node[vertex] (v) at (0,-1.92) {$v$};
      \ifnum\degree=2
        \draw[tree arc] (rest) -- (v);
        \draw[tree arc] (v) -- (zcomponent);
        \draw[active arc] (v) -- (w);
      \else
        \draw[tree arc] (rest) -- (z);
        \draw[tree arc] (z) -- (v);
        \draw[active arc] (z) -- (w);
      \fi
    \end{scope}
  }
  \draw[black!15,line width=.5pt] (0,-2.29) -- (0,1.54);
\end{tikzpicture}
    \caption{The components of $T_i-v$ are marked. Exchanging the orange arcs leaves $(z,v)$ in $T_j$.}
    \label{fig:normalization}
\end{figure}

\begin{proof}
First we let $a_i=d^-_{T_i}(v)$ be the number of incoming arcs of $v$ in $T_i$. Since $\sum_i a_i=d^-_H(v)=k$ by the complete $k$-intersection guarantee, whenever there is some $a_i\geq 2$, there is some other $a_j=0$. Choose any incoming arc $e$ of $v$ in $T_i$, and exchange it symmetrically with $T_j$ using Lemma~\ref{lem:exchange}. The returned arc $f\in T_j$ cannot enter $v$ because $a_j=0$. Thus $a_i$ decreases by one and $a_j$ becomes one. By at most $k-1$ repeated exchanges, every $T_i$ has exactly one arc entering $v$.

Next, let $b_i$ be the number of outgoing arcs of $v$ in $T_i$, after the above exchanges. Their sum is at most $k$, so whenever there is a $b_i\ge 2$, we have some $b_j=0$. In the tree $T_j$, the vertex $v$ is a leaf whose unique  arc is its incoming arc. We denote the arc by $(z,v)$.

In tree $T_i$, $z$ lies in at most one of the (weakly) connected components of $T_i-v$. Since at least two outgoing arcs of $v$ are available, we can choose an outgoing arc $(v,w)$ such that $w$ is not (weakly) connected to $z$ in $T_i-v$. Consequently, $v$ and $z$ remain connected after deleting $(v,w)$ from $T_i$. Therefore, a symmetric exchange for $(v,w)$ will never return $(z,v)$. See \Cref{fig:normalization} for an example of such an exchange. Since $(z,v)$ is the only  arc in $T_j$ that is incident to $v$, the returned arc is not incident to $v$. Thus, the symmetric exchange will preserve each in-degree $a_i=1$ while decreasing the number of zeroes in the out-degrees $\{b_i\}$.  Therefore, in at most $k-1$ additional exchanges, we have each $a_i=1$ and each $b_i\le 1$.
\end{proof}

\subsection{Shortcutting and Recursive Construction}

After a vertex $v$ is normalized, we perform a shortcut for $v$ to eliminate it in the graph. Precisely, we consider the following procedure in each tree $T_i$:

\begin{itemize}
    \item If $v$ has exactly one incoming arc $(u,v)$ and one outgoing arc $(v,w)$, we add $(u,w)$ and delete the original arcs $(u,v)$ and $(v,w)$ to form a new tree $T_i'$.
    \item Otherwise, $v$ has only one incoming arc $(u,v)$ and no outgoing arcs. In this case, we simply delete $(u,v)$ to obtain $T_i'$.
\end{itemize}

\begin{figure}[H]
    \centering
\begin{tikzpicture}[font=\small,line cap=round,line join=round]
  \input{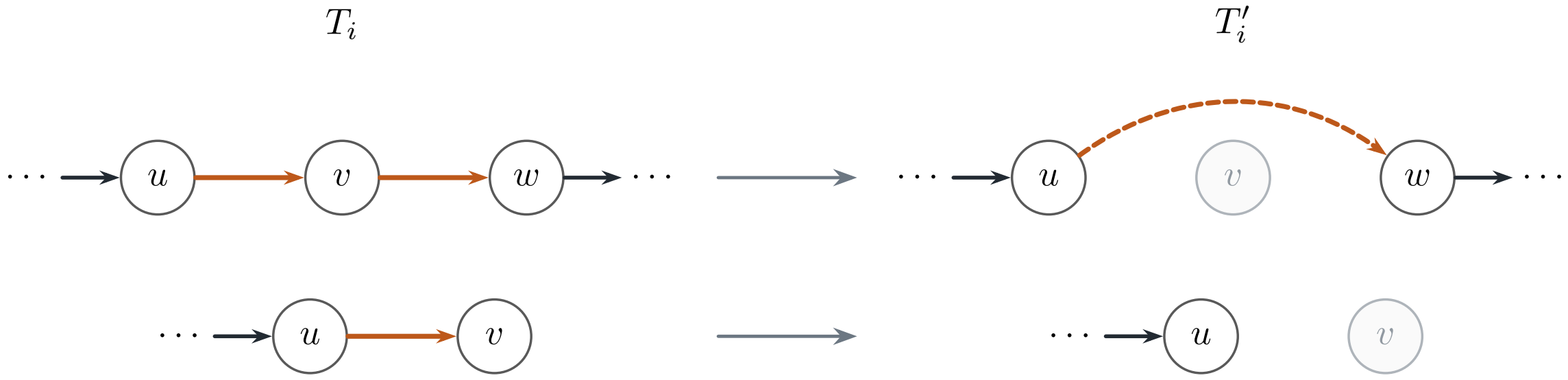}
  \tikzset{isolated/.style={vertex,muted}}
  \node at (0,1.48) {$T_i$};
  \node at (8.60,1.48) {$T_i'$};
  \foreach \Y in {0,-1.53}
    \draw[transition] (3.63,\Y) -- (4.97,\Y);

  \foreach \X/\state/\vstyle in {0/before/vertex,8.60/after/isolated} {
    \begin{scope}[xshift=\X cm]
      \node[vertex] (\state-u) at (-1.78,0) {$u$};
      \node[\vstyle] (\state-v) at (0,0) {$v$};
      \node[vertex] (\state-w) at (1.78,0) {$w$};
      \node at (-3.02,0) {$\cdots$};
      \node at (3.02,0) {$\cdots$};
      \draw[tree arc] (-2.70,0) -- (\state-u);
      \draw[tree arc] (\state-w) -- (2.70,0);

      \node at (-1.55,-1.53) {$\cdots$};
      \node[vertex] (\state-leafu) at (-.31,-1.53) {$u$};
      \node[\vstyle] (\state-leafv) at (1.47,-1.53) {$v$};
      \draw[tree arc] (-1.23,-1.53) -- (\state-leafu);
    \end{scope}
  }
  \draw[active arc] (before-u) -- (before-v);
  \draw[active arc] (before-v) -- (before-w);
  \draw[shortcut] (after-u) to[bend left=36] (after-w);
  \draw[active arc] (before-leafu) -- (before-leafv);
\end{tikzpicture}
    \caption{Eliminating $v$ in $T_i$. In the top row, the dashed shortcut $(u,w)$ replaces the path $u\to v\to w$. In the bottom row, $v$ is a leaf, so we simply delete $(u,v)$.}
    \label{fig:shortcutting}
\end{figure}

See \Cref{fig:shortcutting} for an illustration of this shortcutting procedure. In the resulting graph, $v$ is isolated (linked to no vertex). Let $H'$ be the resulting graph after additionally removing $v$ from the vertex set.
The following lemma shows that $H'$ remains a complete $k$-intersection, with the shortcutted trees forming its tree partition.
\begin{lemma}[Shortcutting]\label{lem:elimination}
$H'$ is a complete $k$-intersection with a tree partition into $\{T_i'\}$. 
\end{lemma}

\begin{proof}
Since $H'$ partitions into spanning trees $\{T_i'\}$, we only need to check the in-degrees. In every replacement $(u,w)$ of $(u,v)$ and $(v,w)$ in the first case, the in- and out-degrees of $u$ and $w$ do not change. In every deletion of $(u,v)$ in the second case, the out-degree of $u$ decreases by one. Therefore, in the resulting graph $H'$, each remaining vertex has the same in-degree $k$ as in $H$, which shows $H'$ is a complete $k$-intersection together with the tree partition $\{T_i'\}$.
\end{proof}

\subsection{Relinking the Trees}

Using the above normalization and shortcutting ideas, one can aim to recursively convert a spanning tree packing $\{T_i\}$ into an arborescence packing $\{A_i\}$ as follows:

\begin{itemize}
    \item Choose a non-root vertex $v$ with $d^+_H(v)\le k$ and normalize $v$ as in Lemma~\ref{lem:normalization}.
    \item Shortcut $v$ and construct the new graph $H'$ with partition $\{T_i'\}$ by eliminating $v$ as done for Lemma~\ref{lem:elimination}.
    \item Recursively convert $\{T_i'\}$ into an arborescence packing $\{A_i'\}$ of $H'$.
    \item Relink $\{A_i'\}$ into an arborescence packing $\{A_i\}$ of $H$ after adding $v$ back. 
\end{itemize}

The final relinking step here is non-trivial. For each shortcut arc $(u,w)$, we want to delete $(u,w)$ and relink $(u,v)$ and $(v,w)$. However, an arborescence $A_i'$ may end up containing two shortcut arcs from tree exchange, so trivial replacement may not generate an arborescence $A_i$. The following lemma shows that, nonetheless, we can relink the trees.
\begin{lemma}[Relinking]\label{lem:relink}
The arborescence packing $\{A_i'\}$ of $H'$ can be relinked into an arborescence packing $\{A_i\}$ of $H$. 
\end{lemma}
\begin{proof}
Let $F$ be all shortcut edges created upon eliminating $v$ when converting $\{T_i\}$ to $\{T_i'\}$, and partition $F$ as $F_i = F \cap A_i'$, where $\{A_i'\}$ is the current arborescence packing.\footnote{Note that an arborescence can have zero or multiple edges marked, as shortcuts may be exchanged in the recursive steps.} A shortcut $(u,w) \in F_i$ records two arcs $(u,v)$ and $(v,w)$. For each $i$, if $F_i\ne\emptyset$, delete $F_i$ from $A_i'$. The resulting directed forest has $|F_i|+1$ components: one containing $r$, and one rooted at the head $w$ of each deleted shortcut edge. At least one deleted shortcut must have its tail $u$ in the root component. This process is shown in
\Cref{fig:relink-delete}.

Choose any such tail $u^*$. Insert its recorded incoming half $(u^*,v)$, and insert the outgoing half $(v, w)$ of every shortcut $(u,w) \in F_i$. This joins the root component through $v$ to the root of each other component. Every vertex except $r$ has one incoming arc and is reachable from $r$, so the result is an arborescence. See \Cref{fig:relink-restore}.

By the above procedure inside each arborescence $A_i$, all outgoing half $(v,w)$ from shortcuts $(u,v) \in F$ are relinked. It remains to deal with all arcs $(u,v)$ either from a leaf arc that was deleted, or the incoming half of a shortcut that has not yet been inserted into any arborescence. Here, we simply relink these arcs to the remaining arborescences $A'_j$ with $F_j=\emptyset$ arbitrarily, ensuring that each such arborescence gets exactly one arc, as shown in \Cref{fig:relinking}. Since there are $k$ incoming arcs of $v$ in total, and each arborescence $A'_j$ receives exactly one incoming arc to $v$, we know all arcs $(u,v)$ have been relinked and also every resulting $A_i$ is an arborescence. Therefore, relinking can be performed successfully.
\end{proof}
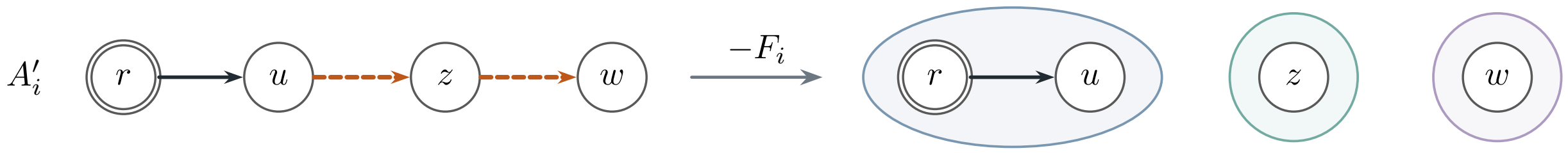
\begin{figure}[H]
    \centering
    \begin{subfigure}{\linewidth}
        \centering
\begin{tikzpicture}[font=\small,line cap=round,line join=round]
  \input{Figures/tree-exchange-styles}
  \node at (0,0) {$A_i'$};
  \node[root vertex] (r) at (1.02,0) {$r$};
  \node[vertex] (u) at (2.62,0) {$u$};
  \node[vertex] (z) at (4.34,0) {$z$};
  \node[vertex] (w) at (6.06,0) {$w$};
  \draw[tree arc] (r) -- (u);
  \draw[shortcut] (u) -- (z);
  \draw[shortcut] (z) -- (w);
  \draw[transition] (6.88,0) -- node[above] {$-F_i$} (8.23,0);

  \begin{scope}[xshift=9.39cm]
    \path[component=treeblue] (.80,0) ellipse[x radius=1.54cm,y radius=.72cm];
    \path[component=treeteal] (3.70,0) circle[radius=.66cm];
    \path[component=treepurple] (5.80,0) circle[radius=.66cm];
    \node[root vertex] (root) at (0,0) {$r$};
    \node[vertex] (tail) at (1.60,0) {$u$};
    \node[vertex] at (3.70,0) {$z$};
    \node[vertex] at (5.80,0) {$w$};
    \draw[tree arc] (root) -- (tail);
  \end{scope}
\end{tikzpicture}
        \caption{Deleting $F_i=\{(u,z),(z,w)\}$ from $A_i'$ leaves three components rooted at $r$, $z$, and $w$.}
        \label{fig:relink-delete}
    \end{subfigure}
    
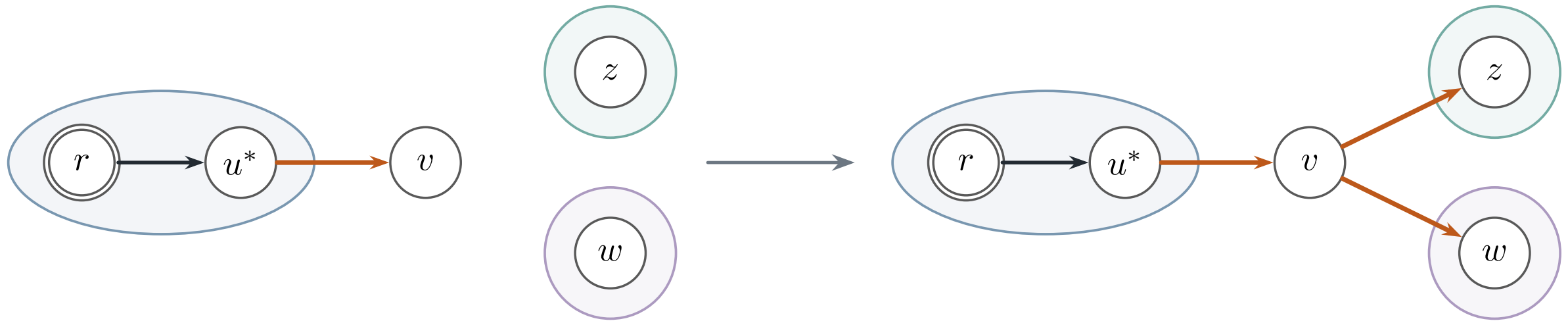
\par\medskip
    \begin{subfigure}{\linewidth}
        \centering
\begin{tikzpicture}[font=\small,line cap=round,line join=round]
  \input{Figures/tree-exchange-styles}
  \foreach \offset/\step in {0/1,8.90/2} {
    \begin{scope}[xshift=\offset cm]
      \path[component=treeblue] (.80,0) ellipse[x radius=1.54cm,y radius=.72cm];
      \path[component=treeteal] (5.32,.91) circle[radius=.66cm];
      \path[component=treepurple] (5.32,-.91) circle[radius=.66cm];
      \node[root vertex] (r) at (0,0) {$r$};
      \node[vertex] (u) at (1.60,0) {$u^*$};
      \node[vertex] (v) at (3.46,0) {$v$};
      \node[vertex] (z) at (5.32,.91) {$z$};
      \node[vertex] (w) at (5.32,-.91) {$w$};
      \draw[tree arc] (r) -- (u);
      \draw[active arc] (u) -- (v);
      \ifnum\step=2
        \draw[active arc] (v) -- (z);
        \draw[active arc] (v) -- (w);
      \fi
    \end{scope}
  }
  \draw[transition] (6.30,0) -- (7.78,0);
\end{tikzpicture}
        \caption{With $u^*=u$ in the root component, we insert $(u,v)$ and then $(v,z)$ and $(v,w)$ to obtain $A_i$.}
        \label{fig:relink-restore}
    \end{subfigure}
    
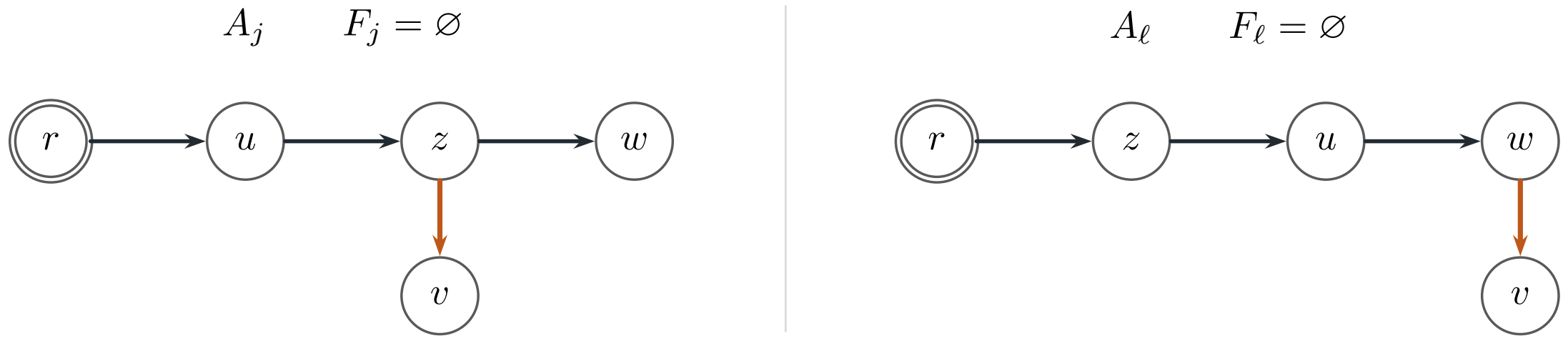
\par\medskip
    \begin{subfigure}{\linewidth}
        \centering
\begin{tikzpicture}[font=\small,line cap=round,line join=round]
  \input{Figures/tree-exchange-styles}
  \foreach \offset/\idx/\first/\second/\tail/\X in {
      0/j/u/z/z/3.60, 8.2/\ell/z/u/w/5.40} {
    \begin{scope}[xshift=\offset cm]
      \node at (2.70,1.05) {$A_{\idx}\qquad F_{\idx}=\emptyset$};
      \node[root vertex] (r) at (0,0) {$r$};
      \node[vertex] (\first) at (1.80,0) {$\first$};
      \node[vertex] (\second) at (3.60,0) {$\second$};
      \node[vertex] (w) at (5.40,0) {$w$};
      \node[vertex] (v) at (\X,-1.43) {$v$};
      \draw[tree arc] (r) -- (\first);
      \draw[tree arc] (\first) -- (\second);
      \draw[tree arc] (\second) -- (w);
      \draw[active arc] (\tail) -- (v);
    \end{scope}
  }
  \draw[black!15,line width=.5pt] (6.80,-1.76) -- (6.80,1.25);
\end{tikzpicture}
        \caption{We attach $v$ to $A_j'$ via the unused half $(z,v)$ of shortcut $(z,w)$ and attach $v$ to $A_\ell'$ via the deleted leaf arc $(w,v)$.}
        \label{fig:relink-incoming}
    \end{subfigure}
    \caption{Relinking the removed vertex $v$.}
    \label{fig:relinking}
\end{figure}

\subsection{Time Complexity}
\label{sec:time-complexity}

We finally discuss the time complexity. Throughout the algorithm, we use link-cut tree data structures to maintain the trees $T_i$ in the recursion steps and the arborescences $A_i$ in the relinking steps. When we delete or add arcs in these trees, we simply update them in the link-cut tree data structure~\cite{sleator1983data,sleator1985self}.\footnote{Note that we don't need to reconstruct link-cut trees in our recursion. We just add and delete edges.} Precisely, we just require the standard fact that link-cut trees efficiently implement the following two types of queries:

\begin{lemma}[\cite{sleator1983data,sleator1985self}]
There exists a data structure that, given an undirected forest $F$ on $n$ vertices undergoing edge insertions and deletions, maintains the following in $O(\log n)$ amortized time:
\begin{itemize}
    \item Given two vertices $x$ and $y$, decide if $x$ and $y$ are connected in $F$.
    \item Given two vertices $x$ and $y$ that are connected in $F$, return the midpoint of the unique tree path from $x$ to $y$.
\end{itemize}
\end{lemma}
Given the above link-cut tree structure, we first show that each symmetric exchange, as stated in Lemma~\ref{lem:exchange}, can be performed in $O(\log^2 n)$ amortized time. Let $T_1,T_2$ be edge-disjoint spanning trees and let $e = (x,y) \in T_1$. We want to find $f\in T_2$ such that both $T_1-e+f$ and $T_2-f+e$ are spanning trees.

There are two connected components in $T_1-e$, one containing $x$ and the other containing $y$. We need to link these two components using an arc $f$ on the unique $(x,y)$-path in $T_2$. Consider the following binary search procedure on the $(x,y)$-path. Let $z$ be the midpoint on the path. If $z$ is connected to $x$ in $T_1-e$, we recurse on the subpath from $z$ to $y$; otherwise we recurse on the subpath from $x$ to $z$. In the end, the algorithm will return an arc $(z_1,z_2)$ where $z_1$ is connected to $x$ in $T_1-e$, and $z_2$ is connected to $y$ in $T_1-e$. Therefore, $f = (z_1,z_2)$ is a valid edge. Since the recursion depth is $O(\log n)$, and each layer takes $O(\log n)$ amortized time in data structure queries, the total (amortized) complexity of each symmetric exchange is $O(\log^2 n)$.

Finally, we analyze the total time complexity of our conversion algorithm:

\begin{itemize}
    \item Finding a vertex $v$ with $d_H^+(v) \leq k$ takes $O(k)$ amortized time by maintaining a priority queue.
    \item For each vertex $v$ we eliminate, the complexity is dominated by $O(k)$ symmetric tree exchanges. The total complexity is thus $O(k \log^2 n)$.
    \item For each vertex $v$ we relink, the complexity is dominated by $O(k)$ arc additions and deletions. The total complexity is thus $O(k \log n)$.
\end{itemize}

Therefore, the overall complexity of all tree exchanges is $O(nk\log^2 n)$.

\section{$k$-intersection and $k$-forest}
\label{sec:k-forest}

Our algorithms for complete $k$-intersection and $k$-tree packing extend directly to the min-cost versions of $k$-intersection in general directed graphs and $k$-forest in undirected graphs. In both cases, we can reduce to the algorithms in \Cref{thm:main-result} and \Cref{thm:k-trees} by adding a set of dummy edges with high cost to guarantee that the underlying graph has a complete $k$-arborescence packing or tree packing.

\paragraph{$k$-Forest.} We first show our reduction for the min-cost $k$-forest problem, which asks for a packing of $k$ edge-disjoint forests $\{F_i\}$ with the maximum number of edges and with minimum total edge cost. We note that when $H$ contains $k$ edge-disjoint spanning trees, the problem asks for $k$ edge-disjoint spanning trees, which is exactly solved by \Cref{thm:k-trees}.

\begin{theorem}
    Min-cost $k$-forest can be solved in $m^{1+o(1)}$ time.
\end{theorem}

We use a simple reduction to \Cref{thm:k-trees}. Below we consider a graph $H$ that does not necessarily contain $k$ edge-disjoint spanning trees. First, we reduce to the case in which $H$ has $\Omega(kn)$ edges by a simple claim.

\begin{claim}
    Suppose a vertex $v \in H$ has degree $d < k$. Then, for any edge $e$ incident to $v$, we have $e \in \cup_{i=1}^k F_i$.
\end{claim}

\begin{proof}
    Suppose $e \notin \cup_{i=1}^k F_i$. We first notice that, since $d < k$, there exists some forest $F_i$ containing no edge incident to $v$. Therefore, $v$ is an isolated vertex in the forest $F_i$, and one could simply put $e$ into $F_i$ to get $k$ forests with larger number of edges. The claim then holds by contradiction.
\end{proof}

Therefore, we can simply delete these low-degree vertices and add all of their incident edges back after computing a packing on the remaining graph. This can be done in linear time, and we then assume that the graph has $m  = \Omega(kn)$ edges. Now consider adding a star $T$ with an arbitrary root and edges to each other vertex in the graph. Give each edge cost $mW+1$, where $W$ is the cost bound in the original graph. Clearly, the graph $H+kT$ contains $k$ spanning trees. We can construct the min-cost $k$-forest in $H$ by considering the min-cost $k$-spanning tree packing in $H + kT$, as shown in the following lemma.

\begin{lemma}
    Suppose $\{T_i\}$ is a min-cost $k$-spanning tree packing in $H+kT$. Then $\{F_i:F_i = T_i \cap H\}$ is a min-cost $k$-forest in $H$.
\end{lemma}

\begin{proof}
    Clearly $\{F_i\}$ is a packing of $k$ forests. We first show that $\{F_i\}$ has a maximum number of edges. Otherwise, there exists another forest packing $\{F_i'\}$ with more edges. One can link every $F_i'$ into $T_i'$ using star edges in $T$. Suppose $\cup_{i=1}^k T_i$ has $t$ edges in the copies of $T$, then $\cup_{i=1}^k T_i'$ has at most $(t-1)$ edges in the copies of $T$. Therefore the cost of $\cup_{i=1}^k T_i'$ is at most $(t-1)(mW+1) + mW$ (from taking all edges in $H$) and the cost of $\cup_{i=1}^k T_i$ is at least $t(mW+1)$, contradicting that ${T_i}$ is a min-cost $k$-spanning tree packing in $H + kT$.

    Next we show $\cup_{i=1}^k F_i$ has minimum cost. This is because the cost of $\{F_i\}$ is exactly the cost of $\{T_i\}$ minus $t(mW+1)$ among all $\{F_i\}$ with same cardinality. Therefore, by minimizing the cost of $\{T_i\}$ we also minimize the cost of $\{F_i\}$.
\end{proof}

In conclusion, we can apply \Cref{thm:k-trees} to $H+kT$ to get $\{T_i\}$ and then get $\{F_i:F_i = T_i \cap H\}$ as a min-cost $k$-forest packing. The total time complexity is $(m+kn)^{1+o(1)} = m^{1+o(1)}$, using our reduction to the assumption that $m  = \Omega(kn)$.

\paragraph{$k$-Intersection.} Next we show how to solve the min-cost $k$-intersection problem in directed graphs, which asks for a $k$-intersection with maximum number of edges and minimum total edge cost. When $G$ is $k$-rooted connected with respect to a root $r$, the problem asks for a min-cost $k$-arborescence packing as in \Cref{thm:main-result}.

\begin{theorem}
    Min-cost $k$-intersection can be solved in $m^{1+o(1)}$ time.
\end{theorem}

We use a simple reduction to \Cref{thm:main-result}. Below we consider a directed graph $G$ that is not necessarily $k$-connected. First, we suppose $G$ has $\Omega(kn)$ edges by the following claims:

\begin{claim} \label{cla:k-inter-reduction}
    Suppose a non-root vertex $v \in G$ has degree $d^+(v) + d^-(v) < k$. Let $G'$ be the graph obtained from $G$ by deleting $\delta^-(v)$ and contracting $v$ to $r$. Let $H$ be any $k$-intersection in $G$, then after deleting $\delta^-(v)$ and contracting $v$ to $r$ in $H$, the resulting subgraph $H'$ of $G'$ is a $k$-intersection.
\end{claim}

\begin{proof}
    Clearly every vertex in $H'$ retains the same in-degree and so has in-degree $k$. We show that $H'$ can be partitioned into $k$ forests by the Nash-Williams condition. Consider every vertex set $S$ inside $H'$:
    \begin{itemize}
        \item If $r \in S$, then $|E(H'[S])| \leq k(|S|-1)$ since $r$ has in-degree zero and every other $v \in S$ has in-degree at most $k$.
        \item Otherwise, $|E(H'[S])|  = |E(H[S])| \leq k(|S|-1)$.
    \end{itemize}
    Therefore, $H'$ partitions into $k$ forests and thus the claim holds.
\end{proof}

\begin{claim}
    Consider $v$ and $G'$ as defined above. Suppose $H'$ is a min-cost $k$-intersection in $G'$. Then $H = H' \cup \delta^-(v)$, with $v$'s original out-edges restored to $v$, is a min-cost $k$-intersection in $G$.
\end{claim}

\begin{proof}
    Suppose $\{F_i'\}$ is an underlying $k$-forest partition for $H'$. Simply undoing the vertex contraction and returning the original out-edges of $v$ to $v$ yields $k$ disjoint forests in $H$ covering all edges but $\delta^{-}(v)$. Then we need to add back in $v$'s original in-edges.  We can do this: since $d^+(v) + d^-(v) < k$, there exist at least $d^-(v)$ forests in the packing containing no edge incident to $v$; adding an edge from $\delta^-(v)$ into each of those forests yields a partition of $H$ into $k$ updated forests $\{F_i\}$. 
    
    Let $H = \cup_{i=1}^k F_i$ for the updated $\{F_i\}$. Clearly $H$ is a $k$-intersection. Suppose $H^*$ is the min-cost $k$-intersection in $G$. First, $H^*$ must contain $\delta^-(v)$, as otherwise we can add edges in $\delta^-(v)$ into $H^*$ same as above. Moreover, by \Cref{cla:k-inter-reduction} we can get a $k$-intersection $(H^*)'\subseteq G'$ after shrinking $v$ to $r$ in $H^*$. 
    
    Since $H'$ is a min-cost $k$-intersection in $G'$, it must have at least as many edges as $(H^*)'$. Therefore $H$ must have at least as many edges as $H^*$, as they add back the same edge set $\delta^-(v)$, and so the two $k$-intersections have an equal number of edges. Also $H'$ must have cost at most the cost of $(H^*)'$, so, since the same edge set $\delta^{-}(v)$ is added to both, $H$ have cost at most the cost of $H^*$, proving that $H$ is also min-cost.
\end{proof}

Therefore, we can repeatedly remove low-degree vertices and still recover the min-cost $k$-intersection. This can be done in linear time, and we henceworth assume that the graph has $m  = \Omega(kn)$ edges. The next step amounts to repeating what we do for $k$-forest.

    Add a star $T$ rooted at $r$ pointing to all other vertices. Give each edge cost $mW+1$, where $W$ is the cost bound in the original graph $G$. Clearly, the graph $G+kT$ then contains $k$ arborescences. We can construct the min-cost $k$-intersection in $G$ by considering the min-cost $k$-arborescence packing in $G + kT$, as shown in the following lemma.

\begin{lemma}
    Suppose $\{T_i\}$ is a min-cost $k$-arborescence packing in $G+kT$. Then $\{F_i:F_i = T_i \cap H\}$ gives a min-cost $k$-intersection $H=\cup_{i=1}^k F_i$ in $G$.
\end{lemma}

\begin{proof}
    Clearly $H$ is a $k$-intersection. We first show that $H$ has a maximum number of edges. Otherwise, there exists another $k$-intersection $H'$ with more edges. One can add star edges in $T$ to $H'$ to make all non-root nodes have in-degree $k$, giving a complete $k$-intersection in $G + kT$ by the Nash-Williams condition, and inducing an arborescence packing $\{T_i'\}$. Suppose $\cup_{i=1}^k T_i$ has $t$ edges in the copies of $T$, then $\cup_{i=1}^k T_i'$ has at most $(t-1)$ edges in the copies of $T$. Therefore the cost of $\cup_{i=1}^k T_i'$ is at most $(t-1)(mW+1) + mW$ (from taking all edges in $H$) and the cost of $\cup_{i=1}^k T_i$ is at least $t(mW+1)$, contradicting that ${T_i}$ is a min-cost $k$-arborescence packing in $G + kT$.

    Next we show $H$ has minimum cost. This is because the cost of $H$ is exactly the cost of $\{T_i\}$ minus $t(mW+1)$ among all $k$-intersections $H$ with same cardinality. Therefore, by minimizing the cost of $\{T_i\}$ we also minimize the cost of $H$.
\end{proof}

In conclusion, we can apply \Cref{thm:main-result} to $G+kT$ to get $\{T_i\}$ and then get $H$ as a min-cost $k$-intersection. The total time complexity is $(m+kn)^{1+o(1)} = m^{1+o(1)}$, using our reduction to the assumption that $m  = \Omega(kn)$.

\begin{remark}
    We use the above approach in order to blackbox the bounds for unit-capacity graphs as in \Cref{thm:main-result} and \Cref{thm:k-trees}. It is also possible to whitebox the flow networks by adding the dummy star $T$ with capacity $k$ on each edge. With minimal changes to the flow networks and representation of trees, the reductions still hold. 
\end{remark} 





{\small
\bibliographystyle{alpha}
\bibliography{references}

@inproceedings{cen2022minimum,
  title={Minimum cuts in directed graphs via partial sparsification},
  author={Cen, Ruoxu and Li, Jason and Nanongkai, Danupon and Panigrahi, Debmalya and Saranurak, Thatchaphol and Quanrud, Kent},
  booktitle={Proceedings of the 62nd Annual IEEE Symposium on Foundations of Computer Science (FOCS)},
  eventyear={2021},
  pages={1147--1158},
  year={2022},
  publisher={IEEE}
}

@article{fleischmann2026directed,
  title={Directed Global Minimum Cut in Almost-Linear Time},
  author={Fleischmann, Henry and Li, Jason and Saranurak, Thatchaphol and Wang, Benyu},
  journal={arXiv preprint arXiv:2610.10898},
  year={2026}
}

@book{frank2011connections,
  title={Connections in combinatorial optimization},
  author={Frank, Andr{\'a}s},
  volume={38},
  year={2011},
  publisher={Oxford University Press}
}

@article{sleator1985self,
  title={Self-adjusting binary search trees},
  author={Sleator, Daniel Dominic and Tarjan, Robert Endre},
  journal={Journal of the ACM (JACM)},
  volume={32},
  number={3},
  pages={652--686},
  year={1985},
  publisher={ACM}
}

@article{sleator1983data,
  title={A data structure for dynamic trees},
  author={Sleator, Daniel Dominic and Tarjan, Robert Endre},
  journal={Journal of Computer and System Sciences},
  volume={26},
  number={3},
  pages={362--391},
  year={1983},
  publisher={Elsevier}
}

@article{edmonds1973edge,
  title={Edge-disjoint branchings},
  author={Edmonds, Jack},
  journal={Combinatorial Algorithms},
  pages={91--96},
  year={1973},
  publisher={Academic Press}
}

@inproceedings{bhalgat2008fast,
  title={Fast edge splitting and {Edmonds}' arborescence construction for unweighted graphs},
  author={Bhalgat, Anand and Hariharan, Ramesh and Kavitha, Telikepalli and Panigrahi, Debmalya},
  booktitle={Proceedings of the 19th Annual ACM-SIAM Symposium on Discrete Algorithms (SODA)},
  pages={455--464},
  year={2008},
  publisher={SIAM}
}

@article{kang2015flow,
  title={Flow rounding},
  author={Kang, Donggu and Payor, James},
  journal={arXiv preprint arXiv:1507.08139},
  year={2015}
}

@article{tarjan1976edge,
  title={Edge-disjoint spanning trees and depth-first search},
  author={Tarjan, Robert Endre},
  journal={Acta Informatica},
  volume={6},
  number={2},
  pages={171--185},
  year={1976},
  publisher={Springer}
}

@article{jiang2026approximating,
  title={Approximating Directed Minimum Cut and Arborescence Packing via Directed Expander Hierarchies},
  author={Jiang, Yonggang and Long, Yaowei and Saranurak, Thatchaphol and Wang, Benyu},
  journal={arXiv preprint arXiv:2512.05300},
  year={2026},
  note={Version 2},
  url={https://arxiv.org/abs/2512.05300}
}

@inproceedings{quanrud2026approximating,
  title={Approximating directed connectivity in almost-linear time},
  author={Quanrud, Kent},
  booktitle={Proceedings of the 58th Annual ACM Symposium on Theory of Computing (STOC)},
  pages={1540--1547},
  year={2026},
  publisher={ACM}
}

@inproceedings{mosenzon2026almost,
  title={Almost-Optimal Approximation Algorithms for Global Minimum Cut in Directed Graphs},
  author={Mosenzon, Ron},
  booktitle={Proceedings of the 58th Annual ACM Symposium on Theory of Computing (STOC)},
  pages={106--117},
  year={2026},
  publisher={ACM},
  doi={10.1145/3798129.3800732},
  url={https://arxiv.org/abs/2512.09080}
}

@article{even1975network,
  title={Network Flow and Testing Graph Connectivity},
  author={Even, Shimon and Tarjan, Robert Endre},
  journal={SIAM Journal on Computing},
  volume={4},
  number={4},
  pages={507--518},
  year={1975},
  doi={10.1137/0204043}
}

@article{mansour1989finding,
  title={Finding the Edge Connectivity of Directed Graphs},
  author={Mansour, Yishay and Schieber, Baruch},
  journal={Journal of Algorithms},
  volume={10},
  number={1},
  pages={76--85},
  year={1989},
  doi={10.1016/0196-6774(89)90024-2}
}

@article{hao1994faster,
  title={A Faster Algorithm for Finding the Minimum Cut in a Directed Graph},
  author={Hao, Jianxiu and Orlin, James B.},
  journal={Journal of Algorithms},
  volume={17},
  number={3},
  pages={424--446},
  year={1994},
  doi={10.1006/jagm.1994.1043}
}

@article{gabow1995matroid,
  title={A Matroid Approach to Finding Edge Connectivity and Packing Arborescences},
  author={Gabow, Harold N.},
  journal={Journal of Computer and System Sciences},
  volume={50},
  number={2},
  pages={259--273},
  year={1995},
  doi={10.1006/jcss.1995.1022}
}

@inproceedings{chekuri2021rooted,
  title={Faster Algorithms for Rooted Connectivity in Directed Graphs},
  author={Chekuri, Chandra and Quanrud, Kent},
  booktitle={Proceedings of the 48th International Colloquium on Automata, Languages, and Programming (ICALP)},
  series={Leibniz International Proceedings in Informatics (LIPIcs)},
  volume={198},
  pages={49:1--49:16},
  year={2021},
  publisher={Schloss Dagstuhl--Leibniz-Zentrum f{\"u}r Informatik},
  doi={10.4230/LIPIcs.ICALP.2021.49},
  url={https://drops.dagstuhl.de/entities/document/10.4230/LIPIcs.ICALP.2021.49}
}

@inproceedings{mulmuley1987matching,
  title={Matching is as easy as matrix inversion},
  author={Mulmuley, Ketan and Vazirani, Umesh V. and Vazirani, Vijay V.},
  booktitle={Proceedings of the 19th Annual ACM Symposium on Theory of Computing (STOC)},
  pages={345--354},
  year={1987},
  publisher={ACM}
}

@incollection{edmonds1979matroid,
  title={Matroid intersection},
  author={Edmonds, Jack},
  booktitle={Annals of Discrete Mathematics},
  volume={4},
  pages={39--49},
  year={1979},
  publisher={Elsevier}
}

@inproceedings{arkhipov2026faster,
  title={Faster algorithms for packing forests in graphs and related problems},
  author={Arkhipov, Pavel and Kolmogorov, Vladimir},
  booktitle={Proceedings of the 37th Annual ACM-SIAM Symposium on Discrete Algorithms (SODA)},
  pages={4023--4042},
  year={2026},
  publisher={SIAM}
}

@article{gabow1992forests,
  title={Forests, frames, and games: Algorithms for matroid sums and applications},
  author={Gabow, Harold N. and Westermann, Herbert H.},
  journal={Algorithmica},
  volume={7},
  number={1},
  pages={465--497},
  year={1992},
  publisher={Springer}
}

@inproceedings{blikstad2023fast,
  title={Fast algorithms via dynamic-oracle matroids},
  author={Blikstad, Joakim and Mukhopadhyay, Sagnik and Nanongkai, Danupon and Tu, Ta-Wei},
  booktitle={Proceedings of the 55th Annual ACM Symposium on Theory of Computing (STOC)},
  pages={1229--1242},
  year={2023},
  publisher={ACM}
}

@inproceedings{quanrud2024faster,
  title={Faster exact and approximation algorithms for packing and covering matroids via push-relabel},
  author={Quanrud, Kent},
  booktitle={Proceedings of the 35th Annual ACM-SIAM Symposium on Discrete Algorithms (SODA)},
  pages={2305--2336},
  year={2024},
  publisher={SIAM}
}

@article{zhou2026minimum,
  title={Minimum-Cost {$k$}-Arborescence Packing in {$\tilde{O}(km + k^4 n)$} Time},
  author={Zhou, Zhaienhe},
  journal={arXiv preprint arXiv:2611.08256},
  year={2026}
}

@inproceedings{chen2022maximum,
  title={Maximum flow and minimum-cost flow in almost-linear time},
  author={Chen, Li and Kyng, Rasmus and Liu, Yang P. and Peng, Richard and Probst Gutenberg, Maximilian and Sachdeva, Sushant},
  booktitle={Proceedings of the 63rd Annual IEEE Symposium on Foundations of Computer Science (FOCS)},
  pages={612--623},
  year={2022},
  publisher={IEEE}
}

@article{gholami2026constructive,
  title={Constructive Arboricity in Almost-Linear Time for Dense Graphs},
  author={Gholami, Iman and Hajiaghayi, Mohammad T. and JafariRaviz, Mahdi and Kaviani, Alireza and Mohammadkhani, Soheil and Shahrezaei, AmirMohammad},
  journal={arXiv preprint arXiv:2610.13937},
  year={2026}
}

@misc{hexagon:2612.01707v1,
  title={Almost-Linear-Time Algorithms for Graphic Matroid Intersection and Constructive Arboricity},
  author={Terao, Tatsuya},
  key={hexagon:2612.01707v1},
  howpublished={Hexagon preprint hexagon:2612.01707v1},
  year={2026},
  url={https://hexagonmath.org/2612.01707v1},
  note={Contributor credit: Tatsuya Terao}
}

@inproceedings{gabowEfficientAlgorithmsIndependent1989,
  title = {Efficient Algorithms for Independent Assignment on Graphic and Linear Matroids},
  booktitle = {Proceedings of the 30th Annual IEEE Symposium on Foundations of Computer Science (FOCS)},
  author = {Gabow, Harold N. and Xu, Ying},
  year = 1989,
  pages = {106--111},
  publisher = {IEEE},
  doi = {10.1109/SFCS.1989.63463},
  urldate = {2025-05-13},
  isbn = {978-0-8186-1982-3},
  langid = {english}
}

@article{gabowEfficientTheoreticPractical1996,
  title = {Efficient Theoretic and Practical Algorithms for Linear Matroid Intersection Problems},
  author = {Gabow, Harold N. and Xu, Ying},
  year = 1996,
  journal = {Journal of Computer and System Sciences},
  volume = {53},
  number = {1},
  pages = {129--147},
  issn = {00220000},
  doi = {10.1006/jcss.1996.0054},
  urldate = {2025-06-10},
  copyright = {https://www.elsevier.com/tdm/userlicense/1.0/},
  langid = {english}
}

@article{tutte1961problem,
  title={On the problem of decomposing a graph into {$n$} connected factors},
  author={Tutte, William Thomas},
  journal={Journal of the London Mathematical Society},
  volume={1},
  number={1},
  pages={221--230},
  year={1961},
  publisher={Oxford University Press}
}

@article{nash1961edge,
  title={Edge-disjoint spanning trees of finite graphs},
  author={Nash-Williams, Crispin St.\ John Alvah},
  journal={Journal of the London Mathematical Society},
  volume={1},
  number={1},
  pages={445--450},
  year={1961},
  publisher={Oxford University Press}
}

@misc{hexagon:2612.02038v1,
  title={Minimum-weight $k$-forest packing by divide and conquer},
  author={Pavel Arkhipov and Vladimir Kolmogorov},
  key={hexagon:2612.02038v1},
  howpublished={Hexagon preprint hexagon:2612.02038v1},
  year={2026},
  note={Contributor credit: Pavel Arkhipov; Vladimir Kolmogorov. Text origin: A mix of human-written and AI-generated. All parts of this contribution have been checked and understood by a human. Declared AI tools: OpenAI Codex 6.2 Astra; OpenAI Codex 6.2 Sol; OpenAI Codex 6.3 Astra},
  url={https://hexagonmath.org/2612.02038v1}
}

@misc{gholami2026constructivearboricityalmostlineartime,
      title={Constructive Arboricity in Almost-Linear Time}, 
      author={Iman Gholami and Mohammad T. Hajiaghayi and Mahdi JafariRaviz and Alireza Kaviani and Soheil Mohammadkhani and AmirMohammad Shahrezaei},
      year={2026},
      eprint={2612.22561},
      archivePrefix={arXiv},
      primaryClass={cs.DS},
      url={https://arxiv.org/abs/2612.22561}, 
}
}

\newpage
\appendix

\end{document}